\documentclass[11pt]{article}
\usepackage[margin=1in]{geometry}
\usepackage{mathptmx}
\usepackage{amsmath,amssymb,bm}
\usepackage{graphicx}
\usepackage{booktabs}
\usepackage{flafter}
\usepackage{tabularx}
\usepackage[labelfont=bf,font=small]{caption}
\usepackage[numbers,sort&compress]{natbib}
\usepackage{url}
\usepackage{xcolor} 
\usepackage{subcaption}
\usepackage{enumitem}
\usepackage{authblk}
\usepackage[colorlinks=true, urlcolor=blue]{hyperref} 

\makeatletter
\newcommand{\FloatBarrier}{\par\begingroup\let\@elt\relax\edef\@tempa{\@botlist\@deferlist\@dbldeferlist}\ifx\@tempa\@empty\else\ifx\@fltovf\relax\clearpage\else\newpage\let\@fltovf\relax\FloatBarrier\fi\fi\endgroup}
\newcommand{\compactlists}{\def\@listi{\leftmargin\leftmargini\parsep\z@\topsep 2pt\partopsep\z@\itemsep 1pt}\let\@listI\@listi\@listi}
\makeatother

\renewcommand{\arraystretch}{1.12}
\title{Neural Parametric Connectome: An Anatomically Grounded Auto-Decoder for Diffusion MRI Signal}

\author[]{James Yu}
\author[]{Alexander Asturias}
\author[]{Bhavya R. Shah}

\affil[]{Department of Radiology, University of Texas Southwestern Medical Center}

\date{
  \vspace{-1em} 
  \url{https://jyprojs.github.io/npc/}
}

\begin{document}

\maketitle
\begin{abstract}
\noindent Multi-shell diffusion magnetic resonance imaging (MRI) provides information about tissue microstructure and white-matter
connections, however, dense angular sampling requires multiple acquisitions and sampling methods and parameters may differ between
institutions. Conventional spherical harmonic interpolation estimates the signal between measured gradient directions with fixed,
predefined basis functions: it constrains what can be represented, degrades when sampling is sparse and noisy, and lacks the
prior that learning across many subjects can provide. We introduce Neural Parametric Connectome (NPC), an
auto-decoder trained on 1,015 Human Connectome Project (HCP) subjects to estimate diffusion MRI signal at any position, b-value and
gradient direction. Each subject is represented by a 4,096-dimensional latent code and multi-resolution feature tables, fitted by
optimization against the shared decoder, which can then be generalized to unseen gradient directions and test subjects. Our
estimated b0-normalized diffusion signal reaches a mean squared error of 0.0064 on held-out gradient directions and 0.0067 on
held-out subjects, with an angular correlation coefficient of 0.84 with the measured signal in white matter. When passed through a
standard tractography pipeline, the model segments the corticospinal tract and medial lemniscus with a Dice overlap of 0.67 $\pm$ 0.04 and 0.66 $\pm$ 0.03 respectively with bundle fractional anisotropy within 3\% of the reference scan, exceeding conventional methods.
\end{abstract}

\section{Introduction}
Diffusion MRI samples a six-dimensional function: a signal $S(\bm{r}, b, \bm{g})$ over position $\bm{r}$, diffusion weighting $b$
and gradient direction $\bm{g} \in \mathbb{S}^{2}$~\cite{basser1994mr}. Tractography reconstructs white matter pathways based on this MRI data and is often utilized in the human brain~\cite{ciccarelli2008diffusion} to identify fiber bundles for either targeting or avoidance. In surgery, the aim is to leave crucial white matter tracts intact, where randomized trial of 238 patients with gliomas involving the pyramidal tract, postoperative motor deterioration occurred in 15.3\% of those operated on with DTI-based neuronavigation versus 32.8\% with routine neuronavigation~\cite{wu2007clinical}. In neuromodulation, patient-specific tractography can help to determine where to treat and has been shown to improve targeting while limiting adverse effects ~\cite{asturias2026mri,krishna2019prospective,shah2020advanced,feltrin2022focused,holcomb2023improving, seas2024four} and for deep brain stimulation in treatment-resistant depression~\cite{rivaposse2018connectomic}. Yet, the anatomy involved is also shared. Fiber bundles share a similar course in the most patients and Horn et. al~\cite{horn2017connectivity} has shown that normative connectomes can partially explain variance in subthalamic stimulation outcomes across cohorts based on general similarities in white matter organization. Clinically relevant white matter anatomy is therefore partly common to all brains and partly specific to the individual.

The margin an interventionalist sees depends on the quality of the reconstruction, with tensor and constrained spherical deconvolution tractography indicating very different apparent safe margins of resection in patients undergoing presurgical imaging~\cite{farquharson2013white}. However, diffusion MRI signal is collected and discretized with differing acquisition parameters or sampling methods across institutions as well as suffer from long acquisitions times and incomplete scans, all of which can fragment downstream analysis and make widespread adoption challenging. Implicit neural representations can model this function continuously and recently been explored in modeling diffusion information, however, existing work fits one network per scan with nothing shared between subjects~\cite{consagra2024neural,dwedari2024estimating,hendriks2025implicit,zeng2026miner}.

Currently, analyses that do combine subjects conventionally establish anatomical correspondence first. Each brain is deformable registered to a template such as MNI152~\cite{fonov2011unbiased} before comparing derived maps. In that approach, correspondence is therefore a preprocessing decision fixed before models see any data, and the diffusion signal must be resampled and reoriented to follow the warp. We take a different route based on the inspiration of DeepSDF~\cite{park2019deepsdf}, in which shared anatomy can serve as a learned prior. We train an auto-decoder~\cite{park2019deepsdf,bojanowski2018optimizing}, which jointly optimizes a mean squared error loss with per-subject latents on 1,015 HCP subjects that are only rigidly aligned to the anterior–posterior commissure axes, as delivered by the HCP pipelines~\cite{al2013minimal}. What brains have in common is absorbed by the shared decoder and hypernetwork~\cite{chauhan2024brief} as a learned prior conditioned on subject-specific structure carried by feature tables and a global code in the subject's native space. We call the model \textit{anatomically grounded} as it shares general anatomical knowledge learned across all subjects, which is not held in a shared template but tied to an explicit spatial representation of that subject's anatomy in its own native space.

Our model follows the Neural Radiance Field approach which is adapted to MRI diffusion signal by substituting gradient vector $\bm{g}$ and strength $b$ for viewing direction. Additionally unlike NeRF, which is supervised only by 2D images with integration of density and color sampled along camera rays, the diffusion signal is measured directly at every voxel, allowing for direct voxel-wise supervision without a rendering step. Our contributions are as follows:
{\compactlists\setlength{\parskip}{0pt}
\begin{itemize}
\item Shared anatomy as a learned prior for neural reconstruction of the brain diffusion MRI signal in subject space.
\item A model that generalizes to unseen subjects, can be fit to any number of acquisitions, and is capable of being queried along any direction.
\item Evaluation with a standard tractography pipeline, comparing automated bundle segmentations from model predictions versus naive
spherical harmonic (SH) interpolation with those of the complete scan.
\end{itemize}}

\section{Related work}

Recent advances in implicit neural representations have demonstrated that high-dimensional signals can be modeled as continuous functions parameterized by neural networks. Coordinate-based representations, including neural fields and related architectures, have been successfully applied to geometry, appearance, and volumetric data by learning functions that can be queried at arbitrary coordinates rather than stored on discrete grids. The introduction of Neural Radiance Fields (NeRF) further popularized this paradigm by showing that complex continuous signals can be represented compactly and reconstructed with high fidelity from sparse observations \cite{mildenhall2020nerf}.

\textbf{Neural radiance fields and feature grids.} Coordinate networks represent signals as continuous functions of
position~\cite{park2019deepsdf,mildenhall2020nerf,mescheder2019occupancy}, with Fourier features~\cite{tancik2020fourier} or periodic activations~\cite{sitzmann2020implicit} supplying high spatial frequencies. Because a plain
network is slow to fit, neural field methods have moved capacity into interpolated feature grids, such as multi-resolution hash tables in
Instant-NGP~\cite{muller2022instant}, sparse octrees of features~\cite{takikawa2021neural}, and voxel grids~\cite{fridovichkeil2022plenoxels,sun2022direct}. Our spatial latents are multi-resolution grids in this sense, but dense at every
level. Such grid-based fields are better described as hybrid than as implicit: the field remains a continuous function of position,
while its parameters are localized in space. Hashing makes that localization approximate, since colliding positions share an entry,
and it bounds memory for scenes that are mostly empty, whereas a brain MRI scan fills its bounding box. 

Direction is commonly handled in two ways in the current
literature. NeRF~\cite{mildenhall2020nerf} concatenates the encoded viewing direction after the density features; Instant-NGP~\cite{muller2022instant} encodes it with
spherical harmonics up to order 4 as network input; PlenOctrees~\cite{yu2021plenoctrees} and Plenoxels~\cite{fridovichkeil2022plenoxels} store spherical-harmonic coefficients
of color per voxel and evaluate them at the viewing direction. We follow the input-encoding route and concatenate the encoded acquisition with the position features late, as in NeRF and instant-NGP, but restrict spherical harmonic basis functions to even orders given the antipodal symmetry of diffusion gradient vectors.

\textbf{Auto-decoders and conditioned fields.} DeepSDF~\cite{park2019deepsdf} introduced auto-decoders which optimize latent codes of different shapes jointly with a shared
decoder, without an encoder~\cite{bojanowski2018optimizing}. Grids of interpolated local codes~\cite{peng2020convolutional,chabra2020deep} and global-plus-local hierarchies~\cite{palafox2021npms,giebenhain2023learning} structure
the latent spatially. Among neural radiance fields, CodeNeRF~\cite{jang2021codenerf} fits shape and texture codes of a new object at test time against a
frozen network, and NeRF in the Wild~\cite{martinbrualla2021nerf} optimizes a per-image appearance embedding. Scene representation networks~\cite{sitzmann2019scene} map a
scene code to the weights of the scene's network with a hypernetwork~\cite{ha2017hypernetworks}. Our hypernetwork instead maps the subject code to
predicted feature tables, and that prediction is used only as a prior on the fitted tables and is not used as a representation in itself
(Sec.~\ref{sec:prior}).

\textbf{Learning q-space structure.} q-Space deep learning~\cite{al2016q}, DeepDTI~\cite{al2020deepdti} and spatio-angular convolutions~\cite{lyon2023spatio} are
feed-forward mappings: the input protocol is fixed at training time, the output lives on the voxel grid, and nothing is shared between
subjects. Our protocol treats acquisition as a separate input coordinate, which can fit an arbitrary number of gradient directions and fits leave a subject representation that can be decoded at any position and acquisition.

\textbf{Implicit representations for diffusion MRI.} Previous work has focused on per-scan representations: neural orientation distribution
fields~\cite{consagra2024neural}, their hash-encoded variant~\cite{dwedari2024estimating}, continuous multi-shell spherical deconvolution~\cite{hendriks2025implicit} and direction-modulated
networks interpolating q-space~\cite{zeng2026miner}. Each optimizes one network per scan, so spatial smoothness is the only prior. Several also
target derived quantities (orientation distributions, deconvolution coefficients); we model the measured signal and leave the
choice of downstream models open.

\textbf{Template space, atlases and harmonization.} 
Conventional atlases such as MNI152~\cite{fonov2011unbiased} average multiple brains following deformable registration to a common space. Individual anatomy is carried by the deformation and the diffusion signal must be resampled and reoriented, all of which can introduce errors to downstream processing. Conditional implicit atlases replace the average image with a network that decodes templates conditioned on age or pathology from per-subject latent codes~\cite{dannecker2025cinema}, but model anatomical contrast only, not diffusion or q-space. Cross-site harmonization maps rotation-invariant spherical-harmonic features between matched cohorts~\cite{karayumak2019retrospective,al2022cross} after registration to a template. Our model applies rigid alignment only, keeps each scan in subject space, and decodes to any protocol. 

\section{Methods}\label{sec:methods}
Our goal is to learn a shared continuous representation of diffusion MRI signals from a population of subjects while preserving subject-specific variability. Given diffusion measurements defined over spatial coordinates, diffusion weighting, and gradient direction, the proposed framework combines a coordinate-based neural representation with a code-conditioned prior that enables information sharing across individuals. This section first describes the dataset, preprocessing, and signal formulation used throughout the study. We then discuss signal symmetries exploited by the model, introduce the network architecture and code-conditioned prior, and detail the optimization procedure. Finally, we describe the evaluation protocol and performance metrics used to assess reconstruction accuracy and generalization.

\subsection{Data and Splits}\label{sec:data}

We use the Human Connectome Project (HCP) Young Adult S1200 release consisting of 1,065 HCP young-adult subjects~\cite{essen2013wu,al2013advances} (1.25 mm isotropic; shells $b = 1000, 2000, 3000$ s/mm\textsuperscript{2} with 90 directions each)
~\cite{al2013minimal,andersson2016integrated}, of which 1,015 subjects were used for training. The dataset comes minimally preprocessed with every subject rigidly aligned to the anterior--posterior commissure axes on a common grid. The validation and test set was organized in the following fashion: 
{\compactlists\setlength{\parskip}{0pt}
\begin{enumerate}[label=\roman*.]
    \item Thirty directions, ten per shell, were selected as part of the validation set. For each direction, volumes acquired within 5\textdegree{} on the same shell are excluded from training; 5\textdegree{} was selected to account for per-subject rotation of the b-vectors by motion correction and alignment.
    \item All acquisitions were held out entirely for 50 subjects, which enabled us to evaluate predictions on completely unseen subjects. 
\end{enumerate}}

\subsection{Signal Model}\label{sec:signal}

For each subject \(s\), diffusion MRI provides a series of three-dimensional images acquired with different diffusion weightings and gradient directions.  Each subject is represented on a \(145 \times 174 \times 145\) grid with \(1.25\,\mathrm{mm}\) isotropic spacing. We denote normalized spatial coordinates by \(\bm{r}=(x,y,z)\), with each coordinate scaled to \([-1,1]\) along its corresponding grid axis. The \(x\)-axis follows the left--right direction, and \(x=0\) corresponds to the mid-sagittal plane of the grid. The data share a common orientation and grid geometry, not exact voxel-wise correspondence across subjects.

An acquisition condition is denoted by \({q}=(b,\bm{g})\), where $b \geq 0$ is the diffusion weighting and $\bm{g}\in\mathbb{S}^2$ is a unit diffusion-encoding direction. Here, \({q}\) denotes the acquisition pair rather than the physical q-space wave vector and  $\log b$ is used as the radial input coordinate. Let \(S_s(\bm{r},{q})\) denote the measured signal for subject \(s\) at spatial location \(\bm{r}\) under acquisition condition \({q}\). We estimate the baseline \(S_{0,s}(\bm{r})\) as the voxel-wise median across all of the subject's interspersed $b=0$ volumes.

To account for temporal changes in global signal intensity, we define a per-volume drift factor \(\alpha_s({q})\). Specifically, we computed the mean intensity within the brain mask per b0 volume, interpolated these values linearly between b0 acquisitions, and divided them by the mean intensity across all b0 volumes. The baseline- and drift-normalized signal is 

\begin{equation} \label{eq:normalized_signal} 
E_s(\bm{r},{q}) = \frac{S_s(\bm{r},{q})} {\alpha_s({q})S_{0,s}(\bm{r})}. 
\end{equation} 

Rather than predicting \(E_s\) directly, the model predicts its shifted logarithm: 

\begin{equation} \label{eq:log_target} 
y_s(\bm{r},{q}) = \log\!\left(E_s(\bm{r},{q})+\varepsilon\right), \qquad \varepsilon=0.05. 
\end{equation} 

For signals substantially larger than \(\varepsilon\), differences in this domain approximately reflect relative signal errors, while the offset limits sensitivity near zero. Before evaluation, predictions are mapped back to the normalized signal domain as 

\begin{equation} \label{eq:inverse_transform} 
\widehat{E}_s(\bm{r},{q}) = \max\!\left\{ \exp\!\left(\widehat{y}_s(\bm{r},{q})\right) -\varepsilon,\, 0 \right\}. 
\end{equation} 

The proposed model is a subject-conditioned function, 

\begin{equation} \label{eq:model_definition} f_{\theta}\!\left(\bm{r},{q};Z_s\right) \approx y_s(\bm{r},{q}), \end{equation} 

where \(\theta\) is shared across subjects and 

\begin{equation} \label{eq:subject_latents} 
Z_s = \left( \bm{z}_{g,s}, \bm{T}_s^{(1)}, \ldots, \bm{T}_s^{(4)}, \bm{R}_s \right), 
\end{equation} 

denotes the subject-specific latent representation, which is comprised of a global latent code, four feature tables, and a residual table, as defined below. Signal normalization is performed within each subject's brain mask and only voxels within the mask are used for training; reconstructed voxels outside of the mask are assigned zero.



\subsection{Symmetries}\label{sec:symmetry}

\begin{figure}[htbp]
\centering
\includegraphics[width=0.75\linewidth]{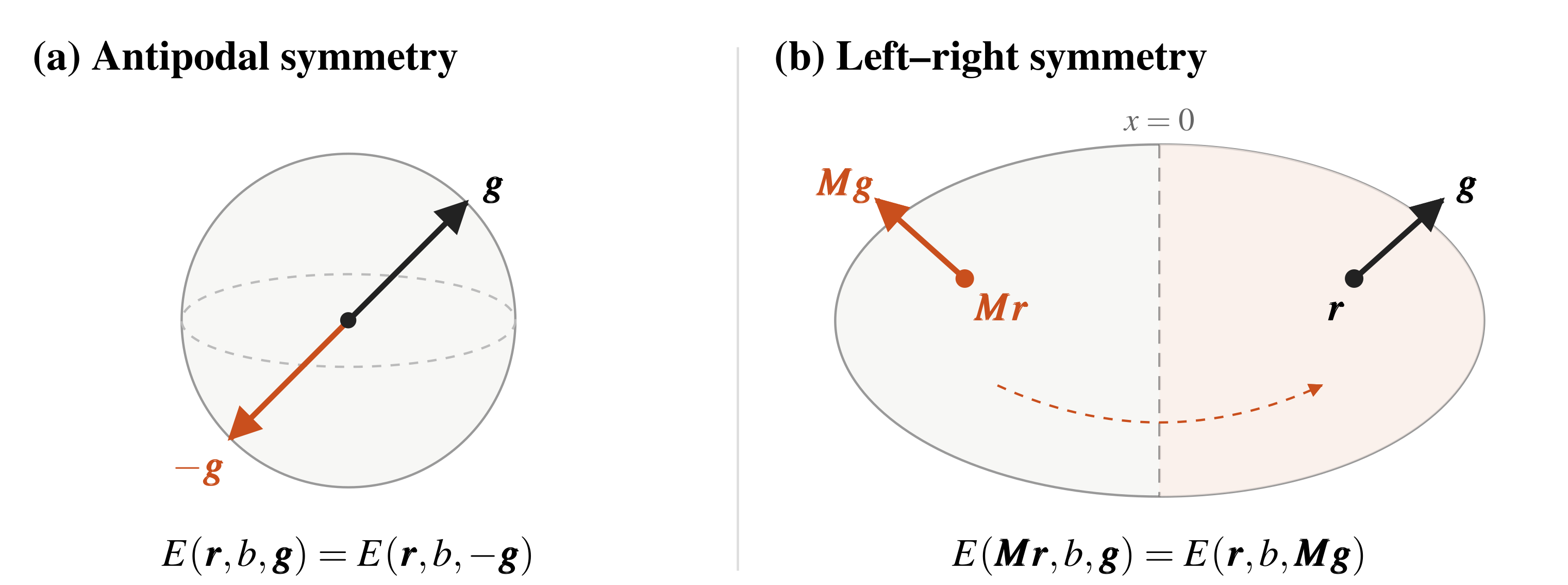}
\caption{\textbf{Symmetries built into the model.} (a) Antipodal symmetry is enforced by using even-order spherical harmonics. (b) Left-right symmetry is leveraged by folding across the mid-sagittal line, $x=0$. For $x<0$, the position $\bm{r}$ and gradient direction $\bm{g}$ are reflected by $\bm{M}=\operatorname{diag}(-1,1,1)$.}
\label{fig:1}
\end{figure}

\textbf{Antipodal symmetry.} The diffusion-weighted magnitude signal is even in the gradient direction,
\textit{E}(\textit{r}, b, \textit{g}) = \textit{E}(\textit{r}, b, $-$\textit{g}), and depicted graphically in Figure~\ref{fig:1}a. We expand the direction in the real spherical harmonic basis $Y_l^m$, with $l$ the order of the harmonic and $m$ its phase,
$|m| \le l$, in the form standard in diffusion MRI~\cite{descoteaux2007regularized,tournier2007robust}. These harmonics satisfy
$Y_l^m(-\bm{g}) = (-1)^l\, Y_l^m(\bm{g})$, so an even function on the sphere has no odd-order component, and we
encode the direction with the even orders only, as is standard for diffusion signals~\cite{descoteaux2007regularized}. This is where the model departs from
the spherical-harmonic direction encodings of radiance fields~\cite{muller2022instant,fridovichkeil2022plenoxels,yu2021plenoctrees}, which keep odd orders because radiance seen from
\textit{d} and from $-$\textit{d} differs. The acquisition is encoded as

\begin{equation}\label{eq:3}
\bm{a}(b, \bm{g}) \;=\; \Big[\, \tfrac{\log(1+b)}{\log(1+b_{\max})},\;\; \tilde{Y}_l^m(\bm{g}) : l \in \{0,2,4,6\},\, |m| \le l \,\Big] \;\in\; \mathbb{R}^{29},
\end{equation}

with $b_{max} = 3000$ s/mm\textsuperscript{2} and $\tilde{Y}_l^m = Y_l^m / \mathrm{rms}(Y_l^m)$ the 28 harmonics of orders 0, 2, 4 and 6 scaled to unit
root-mean-square over the sphere. Because the basis is orthonormal, every harmonic has root-mean-square
$(4\pi)^{-1/2}$ and this scaling is the single constant $\sqrt{4\pi}$. By construction $\bm{a}(b, \bm{g}) = \bm{a}(b, -\bm{g})$: antipodal symmetry holds exactly
for every prediction. 

\textbf{Left--right symmetry.} Let M = diag($-$1, 1, 1) be the reflection through the mid-sagittal plane. If the tissue at
M\textit{r} is the mirror image of the tissue at \textit{r}, diffusion there is often the mirror image too, and

\begin{equation}\label{eq:4}
E(\mathrm{M}\bm{r}, b, \bm{g}) \;=\; E(\bm{r}, b, \mathrm{M}\bm{g}).
\end{equation}

We use this as a prior by folding the spatial tables. With the fold and the accompanying direction

\begin{equation}\label{eq:5}
F(\bm{r}) = (|x|, y, z), \qquad \tilde{\bm{g}}(\bm{r}, \bm{g}) = \begin{cases} \bm{g} & x \ge 0,\\ \mathrm{M}\bm{g} & x < 0,\end{cases}
\end{equation}

both hemispheres read the same half-table, and a query in the left hemisphere is answered as its mirrored query in the right, Figure~\ref{fig:1}b.
The reflection acts trivially on the encoding: $\tilde{Y}_l^m(\mathrm{M}\bm{g}) = \pm\, \tilde{Y}_l^m(\bm{g})$, with the minus sign exactly for
the harmonics that are odd in g\textsubscript{x}, so the fold acts on \textit{a} as a fixed diagonal sign matrix; and because \textit{a} is
even, mirroring by $M$ or by $-M$ is the same operation. Folding halves the number of table parameters and doubles the data seen by
each one.

\textbf{Asymmetry residual.} Real brains are only approximately symmetric, so the fold is a prior rather than a constraint. A
low-resolution table $\bm{R}$ over the unfolded coordinates (x, y, z) is sampled alongside the folded tables; it is the only spatial
latent that can differ between mirrored positions, and therefore carries left--right asymmetry. Its smooth component is regularized ten times more strongly than those of the folded tables (Sec.~\ref{sec:loss}), encouraging shared bilateral structure to be represented primarily by the folded tables.

\subsection{Architecture}\label{sec:arch}
\begin{figure}[htbp]
\centering
\includegraphics[width=\linewidth]{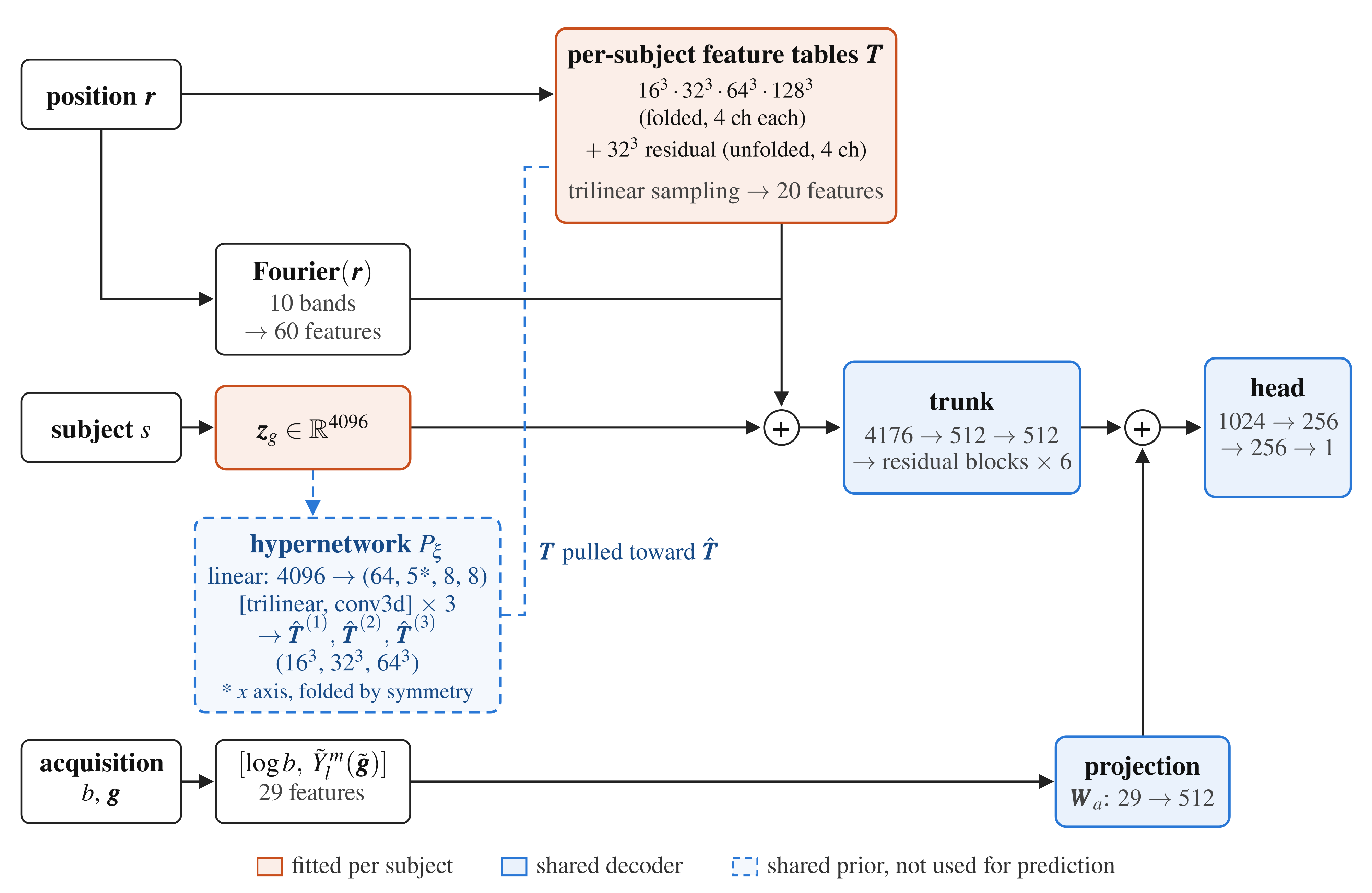}
\caption{\textbf{Model Architecture.} Position samples the subject's folded tables and unfolded residual by trilinear interpolation; the position also enters as Fourier features. Position features, tables and code are then concatenated ($\oplus$) before the trunk, which outputs acquisition-independent features before concatenation with the projected acquisition encoding. The head then maps these combined features into a single prediction of y, not shown. During training, a hypernetwork provides table predictions that serve to regularize the subject-specific representation.}
\label{fig:2}
\end{figure}

The NPC model architecture is shown in Figure~\ref{fig:2} with each component described in depth below. 

\textbf{Multi-resolution feature tables.} The spatial latents of a subject are four tables
$\bm{T}^{(k)} \in \mathbb{R}^{C \times (n_{k}/2 + 1) \times n_{k} \times n_{k} }$ with $C = 4$ channels and
$n_{k} \in \{16, 32, 64, 128\}$. Their nodes form regular lattices over the folded bounding box of the cohort's brain masks,
72.5 $\times$ 191 $\times$ 144 mm; the extent along x is half that of the brain, so the lattice needs $n_{k}/2 + 1$ nodes there. Table~\ref{tab:levels}
lists the node spacing of each level. A level contributes to the trilinear interpolation of its eight nodes around the folded
position,

\begin{equation}\label{eq:6}
\bm{u}^{(k)}(\bm{r}) \;=\; \sum_{\bm{\delta} \in \{0,1\}^3} w_{\bm{\delta}}\big(F(\bm{r})\big)\; \bm{T}^{(k)}\big[\, i(F(\bm{r})) + \bm{\delta} \,\big] \;\in\; \mathbb{R}^{C},
\end{equation}

where \textit{i}($\cdot$) is the lattice cell containing the position and w\textsubscript{$\delta$} the trilinear weights of its corners. This is the
multi-resolution encoding of Instant-NGP~\cite{muller2022instant} with every level stored densely instead of hashed: the finest folded level has
1.06 M nodes, which is affordable per subject, and dense storage removes hash collisions. A single shared table modulated by the code performed
worse in preliminary runs, so the parameters that carry a subject's anatomy are kept per subject and localized in space. The levels serve two distinct purposes.
The \textit{coarse} levels, 16\textsuperscript{3} and 32\textsuperscript{3}, have nodes 5--13 mm apart and describe the layout of ventricles, deep gray matter and major
tracts; structure at this scale is predictable from a compact global code, and the hypernetwork predicts these tables in full. The \textit{fine} levels
resolve individual detail: 64\textsuperscript{3} (2--3 mm) is predicted only in its smooth part, and 128\textsuperscript{3} (1.1--1.5 mm, the voxel scale) is not
predicted by the hypernetwork and holds what is specific to the subject (Sec.~\ref{sec:loss}).

\begin{table}[htbp]
\centering
\caption{\textbf{Feature tables.} Node spacing over the folded brain bounding box, and role in the prior.}
\label{tab:levels}
\footnotesize
\setlength{\tabcolsep}{4.5pt}
\begin{tabularx}{\linewidth}{lccc>{\raggedright\arraybackslash}X}
\toprule
Level & Nodes (folded) & Spacing x / y / z (mm) & Parameters & Prior \\
\midrule
16\textsuperscript{3} $\cdot$ coarse & 9 $\times$ 16 $\times$ 16 & 9.1 / 12.8 / 9.6 & 9,216 & predicted from the global code \\
32\textsuperscript{3} $\cdot$ coarse & 17 $\times$ 32 $\times$ 32 & 4.5 / 6.2 / 4.6 & 69,632 & predicted from the global code \\
64\textsuperscript{3} $\cdot$ fine & 33 $\times$ 64 $\times$ 64 & 2.3 / 3.0 / 2.3 & 540,672 & predicted; penalty split by frequency \\
128\textsuperscript{3} $\cdot$ fine & 65 $\times$ 128 $\times$ 128 & 1.1 / 1.5 / 1.1 & 4,259,840 & not predicted; smooth part tied to the 64\textsuperscript{3} prediction \\
residual R & 32 $\times$ 32 $\times$ 32 (unfolded) & 4.8 / 6.2 / 4.6 & 131,072 & zero \\
\bottomrule
\end{tabularx}
\end{table}

The asymmetry residual of Section~\ref{sec:symmetry}, R $\in$ $\mathbb{R}$\textsuperscript{C $\times$ 32 $\times$ 32 $\times$ 32} is sampled in the same way at the unfolded position,
${v}(\bm{r}) = \mathrm{trilinear}(R, \bm{r}) \in \mathbb{R}^{C}$.

\textbf{Positional encoding.} The unfolded position also enters through sinusoids at ten octave frequencies~\cite{tancik2020fourier},

\begin{equation}\label{eq:7}
\gamma(\bm{r}) \;=\; \big(\sin(2^{j}\bm{r}),\, \cos(2^{j}\bm{r})\big)_{j=0,\ldots,9} \;\in\; \mathbb{R}^{60},
\end{equation}

whose finest wavelength, 2$\pi$/2\textsuperscript{9} in normalized units, is 1.1--1.3 mm. It supplies an absolute, unfolded position, which the folded per-subject tables cannot.

\textbf{Trunk.} An eight-layer ReLU network $\psi$ composed of two fully connected layers of width 512 followed by six residual blocks(${h} \gets {h} + \mathrm{ReLU}(\bm{W}{h})$)~\cite{he2016deep}. This combines position, global code and local features into an acquisition-independent feature,

\begin{equation}\label{eq:8}
\bm{h}(\bm{r}) \;=\; \psi\Big(\big[\, \gamma(\bm{r}),\, \bm{z}_{g},\, \bm{u}^{(1)}(\bm{r}),\, \ldots,\, \bm{u}^{(4)}(\bm{r}),\, \bm{v}(\bm{r}) \,\big]\Big) \;\in\; \mathbb{R}^{512},
\end{equation}

with input width of 4,176 and \textit{z}\textsubscript{g} $\in$ $\mathbb{R}$\textsuperscript{4096} the subject's global code.

\textbf{Acquisition input and head.} The encoded acquisition is projected linearly and concatenated with the trunk feature, and a
MLP head $\eta$ maps the pair to the prediction,

\begin{equation}\label{eq:9}
\hat{y} \;=\; \eta\Big(\big[\, \bm{h}(\bm{r}),\;\; W_{a}\, \bm{a}\big(b, \tilde{\bm{g}}(\bm{r}, \bm{g})\big) + \bm{\beta}_{a} \,\big]\Big),
\end{equation}

with W\textsubscript{a} $\in$ $\mathbb{R}$\textsuperscript{512 $\times$ 29}. This is similar to the late direction input of NeRF~\cite{mildenhall2020nerf}
and Instant-NGP~\cite{muller2022instant}, whose color network takes the position features concatenated with the encoded viewing direction; features
prior to concatenation are independent of the measurement such that latents fitted from one protocol decode to any other. Additionally, the trunk runs only once per voxel regardless of how many volumes are rendered. The decoder $\theta$ = ($\psi$, W\textsubscript{a}, $\bm{\beta}$\textsubscript{a}, $\eta$) has 4.32 M
parameters and per-subject latents consists of 5.01 M parameters from the feature tables (Table~\ref{tab:levels}) with 4,096 from the global code.

\subsection{Code-conditioned prior}\label{sec:prior}

The reconstruction loss alone does not determine where information about each subject's diffusion structure is stored. To create a shared latent space across subjects, a hypernetwork P\textsubscript{$\xi$} was designed to map
the global latent code to the predictions of the first three feature tables,

\begin{equation}\label{eq:10}
P_{\xi}(\bm{z}_{g}) = \big(\hat{\bm{T}}^{(1)}, \hat{\bm{T}}^{(2)}, \hat{\bm{T}}^{(3)}\big),
\end{equation}

and consists of a linear layer that maps the 4,096-dimensional code to 20,480-dimensional latent, which is reshaped into a coarse folded lattice of shape
$(64, 5, 8, 8)$. For each predicted level, sequential trilinear upsampling and 3D convolutions, kernel size of 3, are performed with output heads to match table channel size of 4. The prediction never enters the decoder and acts only as the regularizer to pull feature tables to it's predictions,
thereby training $z_g$ to describe each subject's anatomy. $\hat{\bm{T}}^{(4)}$ is not predicted by the hypernetwork as performance showed plateauing improvements on preliminary runs and our computing environment's memory constraints.

\subsection{Loss}\label{sec:loss}

Let $\|\cdot\|^2$ denote the sum of squares over all entries of a table, $pool(\cdot)$ the operator that average-pools a table to the next coarser
lattice by a factor of two per axis, and $up(\cdot)$ trilinear upsampling back to the original lattice, so that $up(pool(\bm{X})$ is the smooth
component of a table $\bm{X}$ and $\bm{X} - up(pool(\bm{X}))$ its high-frequency remainder. For a batch $\mathcal{D}$ of samples $(s, \bm{r},{q})$, the loss has a data term and five per-subject penalty terms.

\textbf{Data term.}

\begin{equation}\label{eq:11}
\mathcal{L}_{\mathrm{data}} \;=\; \frac{1}{|\mathcal{D}|} \sum_{(s, \bm{r}, {q}) \in \mathcal{D}} \Big( f_{\theta}(\bm{r}, {q}; Z_{s}) - y_{s}(\bm{r}, {q}) \Big)^{2}.
\end{equation}

\textbf{Code.} A quadratic penalty keeps the code bounded,

\begin{equation}
\mathcal{L}_{\mathrm{code}} \;=\; \|\bm{z}_{g}\|^{2}.
\end{equation}

\textbf{Coarse levels} (k = 1, 2) are regularized to their predictions directly, the finer of which is weighted twice as strongly,

\begin{equation}\label{eq:13}
\mathcal{L}_{\mathrm{coarse}} \;=\; \|\bm{T}^{(1)} - \hat{\bm{T}}^{(1)}\|^{2} \;+\; 2\,\|\bm{T}^{(2)} - \hat{\bm{T}}^{(2)}\|^{2}.
\end{equation}

\textbf{Predicted fine level} (k = 3). With $\Delta = \bm{T}^{(3)} - \hat{\bm{T}}^{(3)}$, the smooth part of the deviation is penalized at
full weight and its remainder at a fraction $\kappa$ = 0.1,

\begin{equation}\label{eq:14}
\mathcal{L}_{\mathrm{fine},3} \;=\; \|\mathrm{pool}(\Delta)\|^{2} \;+\; \kappa\,\|\Delta - \mathrm{up}(\mathrm{pool}(\Delta))\|^{2}.
\end{equation}

\textbf{Unpredicted fine level} (k = 4). The 128\textsuperscript{3} table has no prediction of its own; its smooth part, which lives on the 64\textsuperscript{3}
lattice, is tied to the finest prediction available and its remainder shrunk weakly toward zero,

\begin{equation}\label{eq:15}
\mathcal{L}_{\mathrm{fine},4} \;=\; \|\mathrm{pool}(\bm{T}^{(4)}) - \hat{\bm{T}}^{(3)}\|^{2} \;+\; \kappa\,\|\bm{T}^{(4)} - \mathrm{up}(\mathrm{pool}(\bm{T}^{(4)}))\|^{2}.
\end{equation}

\textbf{Asymmetry residual.} Its prior is zero, with the smooth part weighted $\rho$ = 10,

\begin{equation}\label{eq:16}
\mathcal{L}_{\mathrm{res}} \;=\; \rho\,\|\mathrm{pool}(R)\|^{2} \;+\; \kappa\,\|R - \mathrm{up}(\mathrm{pool}(R))\|^{2}.
\end{equation}

\textbf{Total.} With $\lambda$ = $10^{-4}$ and $\mathbb{E}$\textsubscript{s} the mean over the subjects of the batch items,

\begin{equation}\label{eq:17}
\mathcal{L}\big(\theta, \xi, \{Z_{s}\}\big) \;=\; \mathcal{L}_{\mathrm{data}} \;+\; \lambda\, \mathbb{E}_{s}\big[\, \mathcal{L}_{\mathrm{code}} + \mathcal{L}_{\mathrm{coarse}} + \mathcal{L}_{\mathrm{fine},3} + \mathcal{L}_{\mathrm{fine},4} + \mathcal{L}_{\mathrm{res}} \,\big].
\end{equation}

The split in Eqs. 17--19 is what lets fine tables carry information. A fine table receives far fewer samples per entry than a
coarse one (about 65 times fewer at 64\textsuperscript{3} than at 16\textsuperscript{3}). Each entry settles where the pull of the data, which grows with
its number of samples, balances the pull of the penalty, which does not; under a plain quadratic penalty, toward zero or toward a
smooth prediction, the voxel-scale detail of a fine table is therefore pulled back to the prior. The split keeps the full weight on the
smooth part of the deviation, which the code can predict, and applies a tenth of it ($\kappa$ = 0.1) to the remainder, so voxel-scale
detail is set mainly by the data.

\subsection{Training, test-time fitting and protocol completion}\label{sec:training}

A training item is one subject, one gradient direction and 4,096 random brain-mask voxels. One epoch covers every
voxel--direction pair once in expectation ($\approx 2.1 \times 10^{11}$ samples); the model is
trained for two epochs. Shared parameters and latents use separate AdamW~\cite{kingma2015adam} groups (learning rates $4\times 10^{-4}$ and $4\times 10^{-3}$, weight
decay $10^{-3}$ on the shared parameters only, 10-cycle warm-up and cosine decay to one tenth its maximum value), bf16 autocast, batches of 128 items per
GPU on six GPUs. Subjects are sharded across GPUs, so latents are stored locally and only shared gradients are averaged. 

A new subject is fitted by minimizing $\mathcal{L}$ over it latents Z\textsubscript{s} alone, with $\theta$ and $\xi$ frozen (Sec.~\ref{sec:loss}) from N shell-balanced, angularly spread volumes. Evaluation is then performed on the held-out directions. Fit length is set in proportion to the fitted data: the
number of iterations is chosen so that each fitted volume--voxel pair is seen once on average, with a floor of approximately $1.3 \times 10^8$ samples. Fitting a subject requires about 4 GB and rendering approximately 1 GB of GPU memory.

\textbf{Protocol completion.}\label{sec:completion} The complete HCP DWI acquisition protocol can be rendered by fitting any number of DWI acquisitions. All volumes of the subject's protocol at every brain-mask voxel are written as NIfTIs which can be used for downstream tractography. We render the complete protocol for the fifty held-out subjects when fitting different sized subsamples of the total volumes acquired (1, 3, 10, 30) as well as all volumes, as shown in Section~\ref{sec:sparsity}. The 30-volume series are then used as input for downstream evaluation described in (Section~\ref{sec:evaldown}).

\subsection{Evaluation}\label{sec:eval}

All errors are evaluated on the b0-normalized signal S/S\textsubscript{0} itself (\textit{$\hat{E}$} against \textit{E}, Eq.~\eqref{eq:normalized_signal}). We report two metrics: \textbf{MSE}, which is the mean of (\textit{$\hat{E}$} $-$ \textit{E})\textsuperscript{2} on brain-mask voxels and all held-out directions, and \textbf{the angular correlation coefficient (ACC)}~\cite{anderson2005measurement}, which measures the agreement of the signal's angular structure. Specifically, ACC here refers to the correlation
between the even spherical harmonic coefficients of orders 2--6 of the measured and the predicted signal, each fitted to a shell by
least squares~\cite{descoteaux2007regularized}, and averaged over white-matter voxels, defined by the subject's own FreeSurfer segmentation from structural scans labeled as \texttt{wmparc} in the HCP ~\cite{fischl2002whole,al2013minimal}
dataset, or by fiber bundle. The \texttt{wmparc} volume is resampled to the diffusion grid and kept where more than half of a voxel is white matter. We sample 20,000 voxels per held-out subject.

\textbf{Downstream tractography.}\label{sec:evaldown} A synthesized protocol is useful only if the analyses that consume it behave as they would on a measured scan. To this effect, we further evaluate the 30-volume fits of ten held-out subjects with a standard tractography pipeline in DSI Studio~\cite{yeh2025doi} using three conditions against the original data, referred to as the \textit{\textbf{reference scan}}: (i) the 30 acquired volumes analyzed on their own (with all b0 volumes); (ii) a per-shell spherical harmonic interpolation of the same 30 volumes to the full protocol (Laplace--Beltrami regularized least squares~\cite{descoteaux2007regularized} with maximum order l = 2, the highest supported by ten directions per shell); and (iii) NPC's completion. 

Every condition is reconstructed identically, by generalized q-sampling imaging (GQI)~\cite{yeh2010generalized} with a diffusion sampling length ratio of 1.25 and tensor-derived metrics fitted to the b = 1000 s/mm\textsuperscript{2} shell alone. Eleven fiber bundles are then segmented in each condition by the pipeline's automated tract segmentation against its population tract atlas: the corticospinal tract, medial lemniscus, anterior thalamic radiation and optic radiation; the arcuate, inferior fronto-occipital, inferior longitudinal and uncinate fasciculi and the frontoparietal cingulum; and the forceps minor and major. All but the forceps are segmented bilaterally. Bundles are compared with the reference bundle by the Dice coefficient, overlap, and overreach~\cite{al2017challenge}, and by bundle-mean FA and MD. Voxelwise comparisons of fiber orientation and of tensor-derived FA are restricted to the same per-subject white-matter mask used for ACC, described above.

\textbf{Ablations.} We compare the full model with two ablations. \textbf{Shallow decoder:} the
earlier decoder --- a two-layer trunk, a 512 $\to$ 128 $\to$ 1 head, and a projected acquisition that multiplies the
trunk features element-wise instead of concatenation --- with the same latents, prior, loss and schedule (2.48 M decoder parameters against 4.32 M).
\textbf{No 128\textsuperscript{3} level:} the 128\textsuperscript{3} table is removed, so that the finest table is 64\textsuperscript{3}; hypernetwork, decoder, loss and schedule are those of
the full model (0.75 M latent parameters per subject against 5.01 M).

\FloatBarrier
\section{Results}\label{sec:results}

\subsection{Reconstruction}\label{sec:recon}
\begin{figure}[htbp]
\centering
\includegraphics[width=\linewidth]{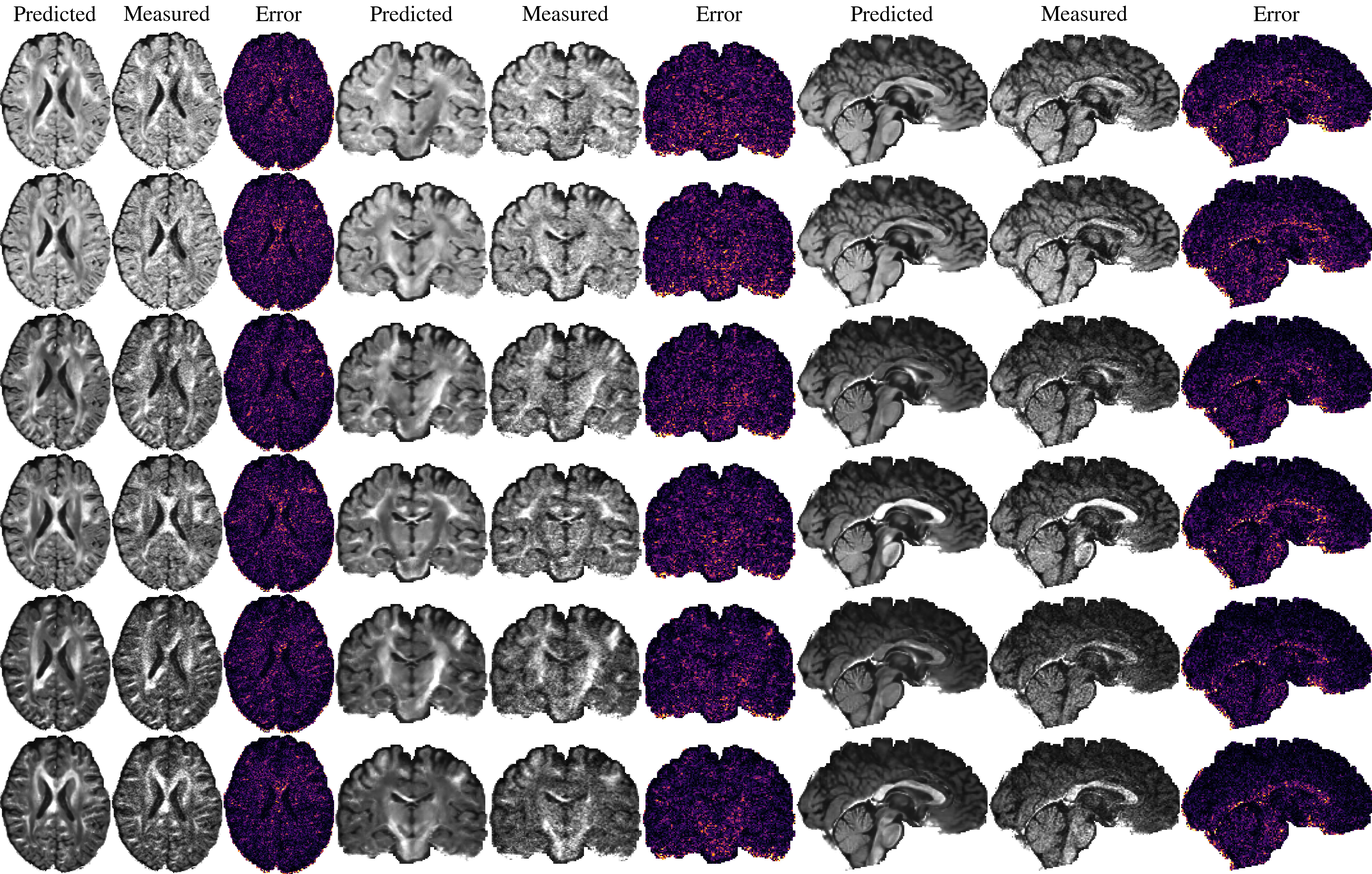}
\caption{\textbf{NPC predictions on Held-out directions for 1 training subject.} Rows: 6 volumes whose gradient directions were never fitted during training with two from each shell (b = 1000, 2000 and 3000, top to bottom); the top row is the volume of Figures~\ref{fig:4}, \ref{fig:5} and~\ref{fig:11}. Columns: axial, coronal and mid-sagittal slices (left to right) with predicted, measured, and absolute error sub-columns. Pixel values are represented as S/S\textsubscript{0} over 0--0.74 at b = 1000, 0--0.61 at b = 2000 and 0--0.55 at b = 3000 with error color scale of 0--0.3 in each row. The measured slices carry noise which is expected in single acquisitions.}
\label{fig:3}
\end{figure}

\begin{figure}[htbp]
\centering

\includegraphics[width=0.54\linewidth]{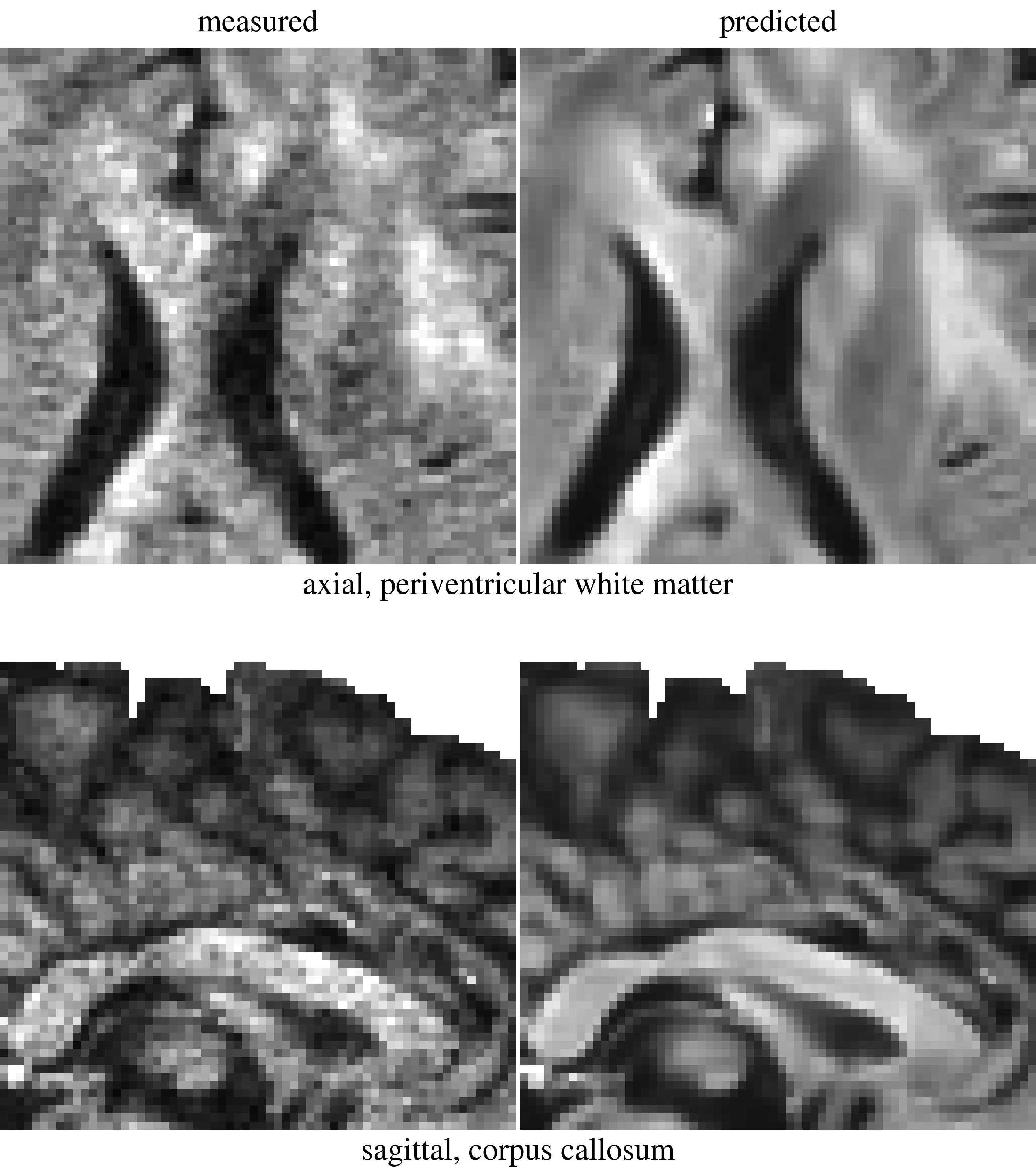}
\captionof{figure}{\small\textbf{Detail at native resolution} (\(1.25\,\mathrm{mm}\), nearest-neighbor rendering), showing the periventricular white matter and left internal capsule on the zoomed-in axial crop (top) and corpus callosum in the zoomed-in sagittal crop (bottom). Grayscale pixel intensities correspond to $S/S_{0}$ over 0 -- 0.86 (axial) and 0 -- 0.71 (sagittal).}
\label{fig:4}
\vspace{0.5em} 
\includegraphics[width=0.96\linewidth]{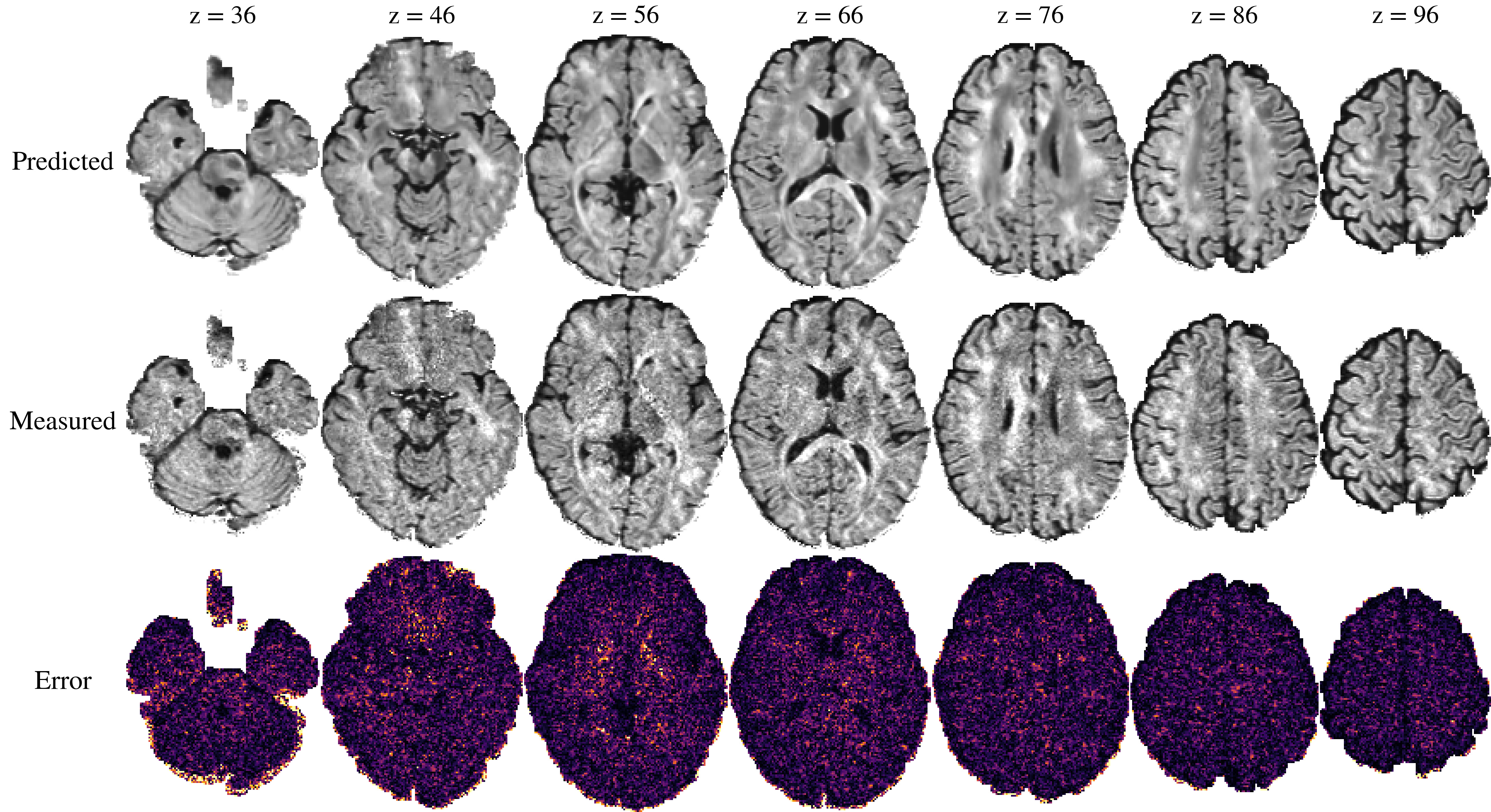}
\captionof{figure}{\small\textbf{Reconstruction at seven axial levels} for the same subject and held-out \(b=1000\,\mathrm{s/mm^2}\) volume as in the top row of Fig.~\ref{fig:3}. Here, \(z\) denotes the slice index going in caudocranial direction. Columns show the predicted signal, measured signal, and absolute error, with grayscale pixel intensities scaled to $S/S_{0}$ over 0 -- 0.77 an error range of 0 -- 0.3.} 
\label{fig:5} 
\end{figure}

\begin{figure}[htbp]
\centering
\includegraphics[width=\linewidth]{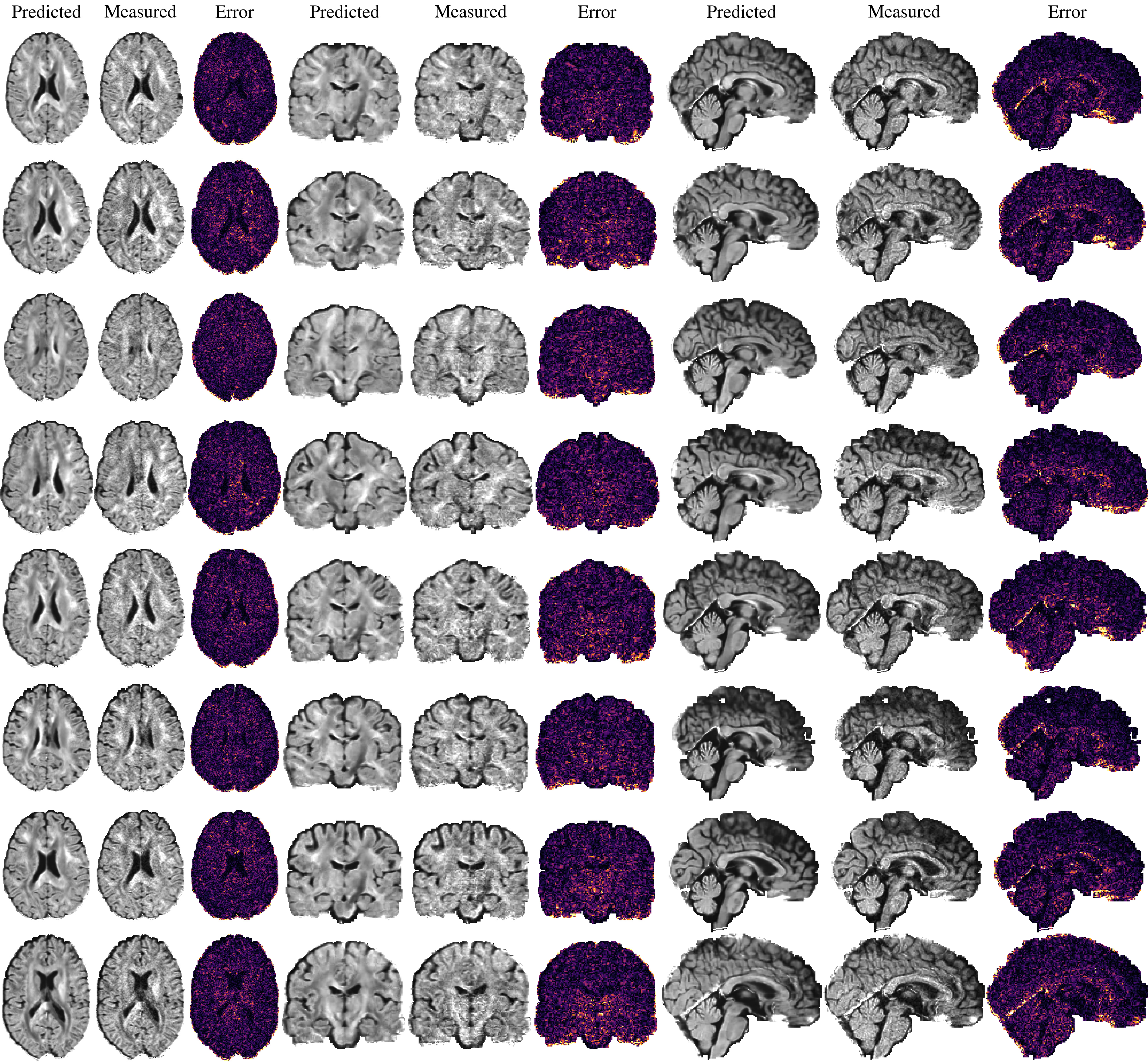}
\caption{\textbf{Held-out subjects fitted on all of their training volumes}. For all subjects the decoder was frozen. Rows, from top to bottom represent subjects 103818, 104820, 109830, 111413, 114823, 129331, 140319 and 146836. A held-out b = 1000 volume in axial, coronal and mid-sagittal planes are shown from left to right with predicted, measured and absolute error sub-columns. Pixel intensities show $S/S_{0}$ from 0 -- 0.76 with error color scale of 0 -- 0.3.}
\label{fig:6}
\end{figure}

On training subjects, the full model predicts directions excluded from fitting with an MSE of 0.0064 $\pm$ 0.0012 and an ACC of 0.852 $\pm$ 0.016 (Table~\ref{tab:3}). Figure~\ref{fig:3} shows predicted signal of one training subjects at different validation directions with zoomed-in axial crops and multiple axial levels at one of these shown in Figures~\ref{fig:4}--\ref{fig:5}. Unseen subjects fitted on all volumes reaches a MSE of 0.0067 $\pm$ 0.0009 and ACC of 0.842 $\pm$ 0.016 with a few example test subjects shown in Figure~\ref{fig:6}. Ablations performed with a shallow decoder or no $128^3$ table performs worse with higher MSE and lower ACC on validation directions, as shown on Table ~\ref{tab:3}. 

\begin{table}[htbp]
\centering
\caption{\textbf{Accuracy on training subjects.} MSE $\pm$ SD on S/S\textsubscript{0} over held-out
directions on the whole brain across the 947 training subjects that have at least one held-out direction. Mean ACC$ \pm$ SD on per-subject white matter segmentations at b = 2000 s/mm\textsuperscript{2} (using approx. 4,096 voxels per subject) across the same 947 subjects. Latent parameters are per subject.}
\label{tab:3}
\small
\setlength{\tabcolsep}{4.5pt}
\resizebox{\ifdim\width>\linewidth\linewidth\else\width\fi}{!}{%
\begin{tabular}{lccc}
\toprule
Model & Latent parameters & MSE & ACC \\
\midrule
Full model & 5,014,528 & 0.0064 $\pm$ 0.0012 & 0.852 $\pm$ 0.016 \\
Shallow decoder & 5,014,528 & 0.0067 $\pm$ 0.0012 & 0.828 $\pm$ 0.017 \\
No 128\textsuperscript{3} level & 754,688 & 0.0071 $\pm$ 0.0013 & 0.833 $\pm$ 0.016 \\
\bottomrule
\end{tabular}}
\end{table}

\FloatBarrier
\subsection{Protocol sparsity}\label{sec:sparsity}

\begin{figure}[htbp]
\centering
\includegraphics[width=0.95\linewidth]{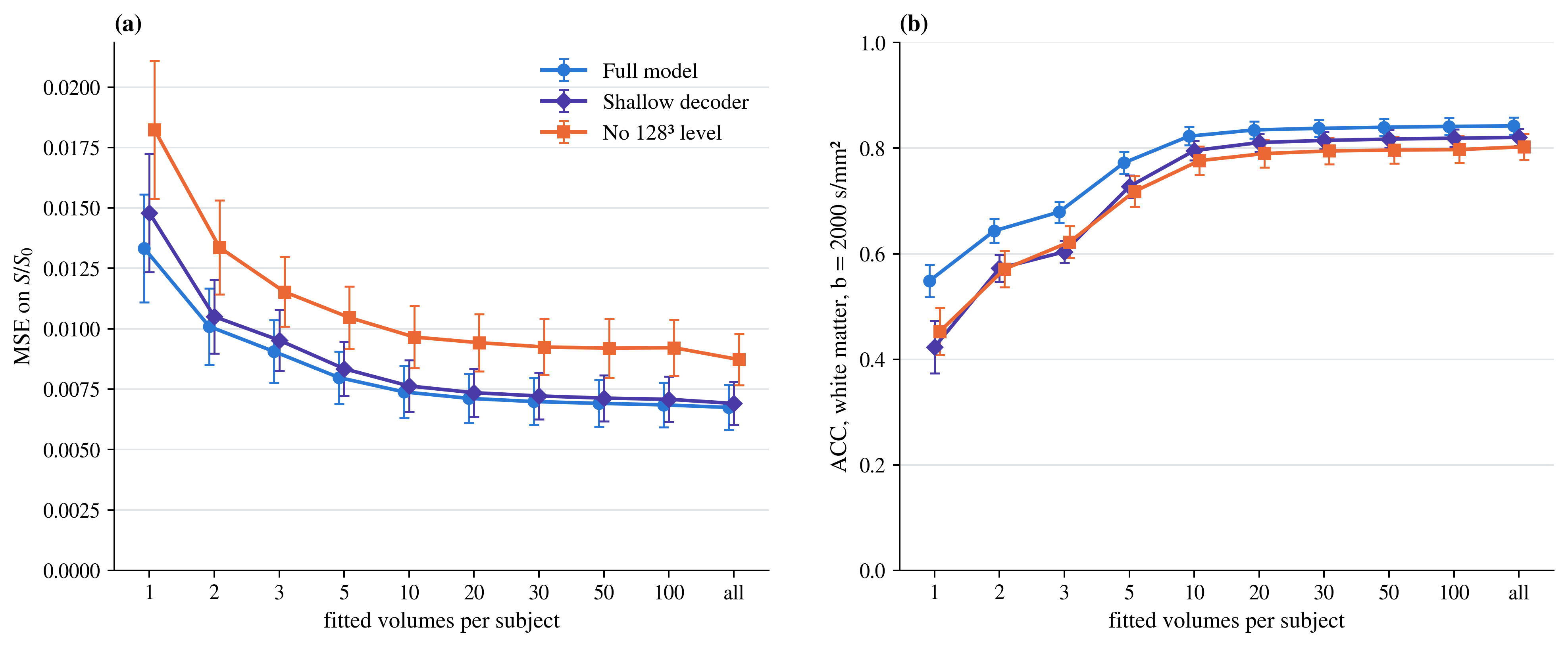}
\caption{\textbf{Accuracy on held-out subjects against the number of fitted volumes}. All fits were performed with the decoder frozen with error bars showing mean $\pm$ SD across subjects.
(a) MSE on S/S\textsubscript{0} over held-out directions on all brain voxels. 
(b) ACC in white matter voxels at b = 2000 s/mm\textsuperscript{2} 
.}
\label{fig:7}
\end{figure}

\begin{figure}[htbp]
\centering
\includegraphics[width=1\linewidth]{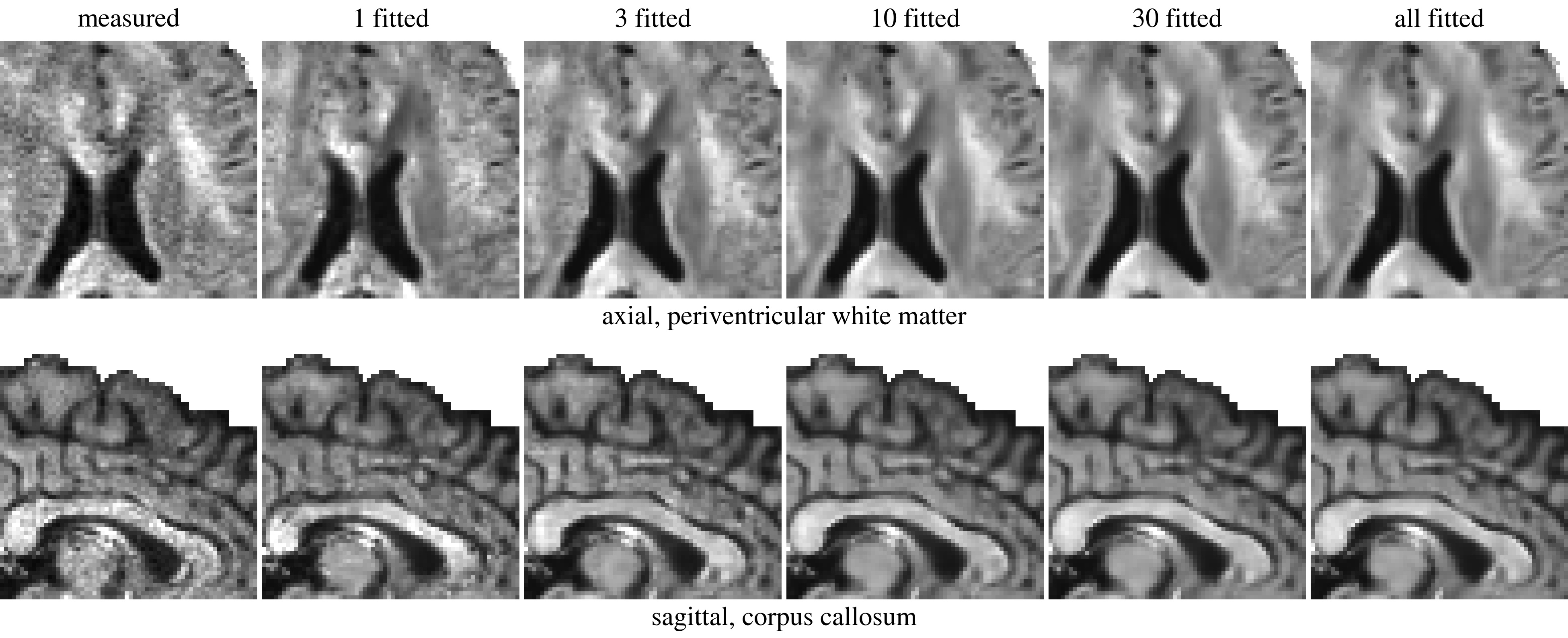}
\caption{\textbf{Prediction against the number of fitted volumes.} Zoomed-in axial crops of periventricular white matter (top) and sagittal crops of the corpus callosum (bottom) of the measured volume and NPC renders when fitted from 1, 3, 10, 30 and all volumes, on a held-out subject at a held-out b = 1000 acquisition. Pixel intensities are scaled to show $S/S_{0}$ over 0 -- 0.87 (axial) and 0 -- 0.75 (sagittal)}
\label{fig:8}
\end{figure}

Accuracy degrades gradually down to ten fitted volumes (MSE 0.0073, ACC 0.823) and steeply below five, reaching an MSE of
0.0134 and an ACC of 0.548 from a single volume, where the tables are under-determined and the fit relies on the prediction based on the global code
(Figure~\ref{fig:7}). The fit still recovers anatomy at the sparse budgets, as shown in Figure~\ref{fig:8}.

\FloatBarrier
\subsection{Downstream tractography}\label{sec:downstream}

\begin{table}[htbp]
\centering
\caption{\textbf{Bundle agreement with the reference scan.} Dice, overlap (OL), and overreach (OR)~\cite{al2017challenge} on ten held-out subjects when fitted on 30 volumes; mean $\pm$ SD over each bundle with left and right pooled (n = 20, except the forceps, which are single bundles, n = 10, and the arcuate, n = 19 as automated segmentation from one subject's reference scan of the right arcuate failed and was excluded). IFOF: inferior fronto-occipital fasciculus; ILF: inferior longitudinal fasciculus. The highest Dice, highest overlap and lowest overreach among the three 30-volume conditions are in bold compared before rounding.}
\label{tab:4}
\footnotesize
\renewcommand{\arraystretch}{1.0}
\setlength{\tabcolsep}{5pt}
\begin{tabular}{llccc}
\toprule
Bundle & Condition & Dice & OL & OR \\
\midrule
Corticospinal & NPC & \textbf{0.67 $\pm$ 0.04} & 0.61 $\pm$ 0.06 & \textbf{0.22 $\pm$ 0.11} \\
 & subsampled scan & 0.61 $\pm$ 0.06 & \textbf{0.63 $\pm$ 0.09} & 0.46 $\pm$ 0.13 \\
 & SH interpolation & 0.59 $\pm$ 0.07 & 0.55 $\pm$ 0.10 & 0.33 $\pm$ 0.14 \\
\addlinespace[1pt]
Medial lemniscus & NPC & \textbf{0.66 $\pm$ 0.03} & 0.58 $\pm$ 0.06 & \textbf{0.18 $\pm$ 0.08} \\
 & subsampled scan & 0.63 $\pm$ 0.04 & \textbf{0.66 $\pm$ 0.07} & 0.45 $\pm$ 0.12 \\
 & SH interpolation & 0.64 $\pm$ 0.05 & 0.66 $\pm$ 0.08 & 0.39 $\pm$ 0.13 \\
\addlinespace[1pt]
Ant. thalamic rad. & NPC & \textbf{0.69 $\pm$ 0.02} & 0.64 $\pm$ 0.04 & \textbf{0.23 $\pm$ 0.08} \\
 & subsampled scan & 0.65 $\pm$ 0.04 & \textbf{0.68 $\pm$ 0.06} & 0.41 $\pm$ 0.12 \\
 & SH interpolation & 0.64 $\pm$ 0.05 & 0.58 $\pm$ 0.06 & 0.23 $\pm$ 0.07 \\
\addlinespace[1pt]
Optic radiation & NPC & \textbf{0.70 $\pm$ 0.04} & 0.66 $\pm$ 0.06 & \textbf{0.23 $\pm$ 0.10} \\
 & subsampled scan & 0.63 $\pm$ 0.07 & \textbf{0.67 $\pm$ 0.13} & 0.46 $\pm$ 0.20 \\
 & SH interpolation & 0.62 $\pm$ 0.08 & 0.65 $\pm$ 0.11 & 0.47 $\pm$ 0.24 \\
\addlinespace[1pt]
Arcuate & NPC & \textbf{0.62 $\pm$ 0.10} & 0.59 $\pm$ 0.09 & \textbf{0.31 $\pm$ 0.13} \\
 & subsampled scan & 0.61 $\pm$ 0.09 & \textbf{0.62 $\pm$ 0.10} & 0.42 $\pm$ 0.16 \\
 & SH interpolation & 0.56 $\pm$ 0.10 & 0.51 $\pm$ 0.11 & 0.31 $\pm$ 0.12 \\
\addlinespace[1pt]
IFOF & NPC & \textbf{0.70 $\pm$ 0.02} & 0.64 $\pm$ 0.03 & \textbf{0.19 $\pm$ 0.05} \\
 & subsampled scan & 0.65 $\pm$ 0.04 & \textbf{0.65 $\pm$ 0.06} & 0.35 $\pm$ 0.10 \\
 & SH interpolation & 0.67 $\pm$ 0.05 & 0.64 $\pm$ 0.07 & 0.27 $\pm$ 0.07 \\
\addlinespace[1pt]
ILF & NPC & 0.68 $\pm$ 0.03 & 0.63 $\pm$ 0.04 & \textbf{0.21 $\pm$ 0.04} \\
 & subsampled scan & 0.66 $\pm$ 0.06 & \textbf{0.69 $\pm$ 0.08} & 0.39 $\pm$ 0.10 \\
 & SH interpolation & \textbf{0.69 $\pm$ 0.04} & 0.69 $\pm$ 0.05 & 0.31 $\pm$ 0.09 \\
\addlinespace[1pt]
Uncinate & NPC & 0.70 $\pm$ 0.03 & 0.61 $\pm$ 0.04 & \textbf{0.14 $\pm$ 0.05} \\
 & subsampled scan & 0.71 $\pm$ 0.04 & \textbf{0.86 $\pm$ 0.03} & 0.58 $\pm$ 0.14 \\
 & SH interpolation & \textbf{0.76 $\pm$ 0.02} & 0.82 $\pm$ 0.03 & 0.34 $\pm$ 0.06 \\
\addlinespace[1pt]
Cingulum & NPC & \textbf{0.70 $\pm$ 0.03} & 0.65 $\pm$ 0.05 & \textbf{0.19 $\pm$ 0.06} \\
 & subsampled scan & 0.69 $\pm$ 0.05 & \textbf{0.72 $\pm$ 0.07} & 0.37 $\pm$ 0.08 \\
 & SH interpolation & 0.70 $\pm$ 0.05 & 0.67 $\pm$ 0.06 & 0.25 $\pm$ 0.07 \\
\addlinespace[1pt]
Forceps minor & NPC & 0.78 $\pm$ 0.03 & 0.72 $\pm$ 0.03 & \textbf{0.14 $\pm$ 0.06} \\
 & subsampled scan & 0.79 $\pm$ 0.03 & \textbf{0.80 $\pm$ 0.04} & 0.24 $\pm$ 0.05 \\
 & SH interpolation & \textbf{0.80 $\pm$ 0.03} & 0.78 $\pm$ 0.04 & 0.18 $\pm$ 0.05 \\
\addlinespace[1pt]
Forceps major & NPC & 0.75 $\pm$ 0.03 & 0.69 $\pm$ 0.03 & \textbf{0.14 $\pm$ 0.04} \\
 & subsampled scan & 0.76 $\pm$ 0.01 & 0.76 $\pm$ 0.03 & 0.25 $\pm$ 0.06 \\
 & SH interpolation & \textbf{0.78 $\pm$ 0.03} & \textbf{0.80 $\pm$ 0.04} & 0.25 $\pm$ 0.07 \\
\bottomrule
\end{tabular}
\end{table}

\begin{table}[htbp]
\centering
\caption{\textbf{Bundle diffusion metrics.} The same bundles and subjects as Table~\ref{tab:4}, with the reference scan, the subject's reference scan, as the first row of each bundle. Fractional anisotropy (FA), mean diffusivity (MD), and ACC metrics of the diffusion tensor with metrics closest to the reference in bold. Each metric is measured over that condition's defined bundle, so they are the combined effect of changes in the tensor and changes in the segmented volume. ACC is not reported for the subsampled scan, which has no signal at the shell's other directions and perfectly matches the reference scan in the subsampled directions.}
\label{tab:5}
\footnotesize
\renewcommand{\arraystretch}{1.0}
\setlength{\tabcolsep}{5pt}
\begin{tabular}{llccc}
\toprule
Bundle & Condition & FA & MD (10\textsuperscript{$-$3} mm\textsuperscript{2}/s) & ACC \\
\midrule
Corticospinal & Reference scan & 0.528 $\pm$ 0.017 & 0.734 $\pm$ 0.017 & -- \\
 & NPC & \textbf{0.516 $\pm$ 0.021} & 0.729 $\pm$ 0.021 & \textbf{0.858 $\pm$ 0.013} \\
 & subsampled scan & 0.559 $\pm$ 0.024 & 0.753 $\pm$ 0.028 & -- \\
 & SH interpolation & 0.467 $\pm$ 0.022 & \textbf{0.735 $\pm$ 0.029} & 0.770 $\pm$ 0.021 \\
\addlinespace[1pt]
Medial lemniscus & Reference scan & 0.490 $\pm$ 0.020 & 0.768 $\pm$ 0.022 & -- \\
 & NPC & \textbf{0.476 $\pm$ 0.025} & \textbf{0.773 $\pm$ 0.027} & \textbf{0.813 $\pm$ 0.029} \\
 & subsampled scan & 0.506 $\pm$ 0.022 & 0.785 $\pm$ 0.037 & -- \\
 & SH interpolation & 0.416 $\pm$ 0.021 & 0.779 $\pm$ 0.033 & 0.745 $\pm$ 0.029 \\
\addlinespace[1pt]
Ant. thalamic rad. & Reference scan & 0.426 $\pm$ 0.025 & 0.752 $\pm$ 0.041 & -- \\
 & NPC & \textbf{0.410 $\pm$ 0.030} & 0.738 $\pm$ 0.043 & \textbf{0.796 $\pm$ 0.020} \\
 & subsampled scan & 0.481 $\pm$ 0.030 & \textbf{0.741 $\pm$ 0.054} & -- \\
 & SH interpolation & 0.397 $\pm$ 0.030 & 0.733 $\pm$ 0.053 & 0.667 $\pm$ 0.027 \\
\addlinespace[1pt]
Optic radiation & Reference scan & 0.514 $\pm$ 0.045 & 0.783 $\pm$ 0.061 & -- \\
 & NPC & \textbf{0.499 $\pm$ 0.042} & \textbf{0.780 $\pm$ 0.056} & \textbf{0.834 $\pm$ 0.018} \\
 & subsampled scan & 0.539 $\pm$ 0.033 & 0.788 $\pm$ 0.046 & -- \\
 & SH interpolation & 0.443 $\pm$ 0.040 & 0.776 $\pm$ 0.051 & 0.778 $\pm$ 0.024 \\
\addlinespace[1pt]
Arcuate & Reference scan & 0.464 $\pm$ 0.037 & 0.740 $\pm$ 0.039 & -- \\
 & NPC & \textbf{0.444 $\pm$ 0.036} & \textbf{0.741 $\pm$ 0.039} & \textbf{0.813 $\pm$ 0.015} \\
 & subsampled scan & 0.493 $\pm$ 0.032 & 0.750 $\pm$ 0.041 & -- \\
 & SH interpolation & 0.402 $\pm$ 0.029 & 0.751 $\pm$ 0.039 & 0.740 $\pm$ 0.026 \\
\addlinespace[1pt]
IFOF & Reference scan & 0.515 $\pm$ 0.022 & 0.777 $\pm$ 0.027 & -- \\
 & NPC & 0.493 $\pm$ 0.023 & \textbf{0.777 $\pm$ 0.024} & \textbf{0.818 $\pm$ 0.015} \\
 & subsampled scan & \textbf{0.527 $\pm$ 0.025} & 0.789 $\pm$ 0.034 & -- \\
 & SH interpolation & 0.437 $\pm$ 0.024 & 0.775 $\pm$ 0.033 & 0.744 $\pm$ 0.021 \\
\addlinespace[1pt]
ILF & Reference scan & 0.466 $\pm$ 0.020 & 0.775 $\pm$ 0.026 & -- \\
 & NPC & \textbf{0.447 $\pm$ 0.023} & \textbf{0.776 $\pm$ 0.027} & \textbf{0.810 $\pm$ 0.016} \\
 & subsampled scan & 0.495 $\pm$ 0.028 & 0.788 $\pm$ 0.031 & -- \\
 & SH interpolation & 0.405 $\pm$ 0.025 & 0.777 $\pm$ 0.030 & 0.749 $\pm$ 0.017 \\
\addlinespace[1pt]
Uncinate & Reference scan & 0.382 $\pm$ 0.026 & 0.820 $\pm$ 0.040 & -- \\
 & NPC & \textbf{0.366 $\pm$ 0.025} & 0.809 $\pm$ 0.036 & \textbf{0.712 $\pm$ 0.019} \\
 & subsampled scan & 0.425 $\pm$ 0.024 & \textbf{0.823 $\pm$ 0.036} & -- \\
 & SH interpolation & 0.342 $\pm$ 0.022 & 0.817 $\pm$ 0.038 & 0.585 $\pm$ 0.026 \\
\addlinespace[1pt]
Cingulum & Reference scan & 0.469 $\pm$ 0.039 & 0.764 $\pm$ 0.041 & -- \\
 & NPC & \textbf{0.452 $\pm$ 0.039} & 0.758 $\pm$ 0.040 & \textbf{0.783 $\pm$ 0.028} \\
 & subsampled scan & 0.502 $\pm$ 0.038 & \textbf{0.769 $\pm$ 0.040} & -- \\
 & SH interpolation & 0.420 $\pm$ 0.035 & 0.755 $\pm$ 0.047 & 0.709 $\pm$ 0.040 \\
\addlinespace[1pt]
Forceps minor & Reference scan & 0.505 $\pm$ 0.032 & 0.787 $\pm$ 0.035 & -- \\
 & NPC & \textbf{0.494 $\pm$ 0.029} & \textbf{0.771 $\pm$ 0.033} & \textbf{0.807 $\pm$ 0.011} \\
 & subsampled scan & 0.545 $\pm$ 0.030 & 0.765 $\pm$ 0.041 & -- \\
 & SH interpolation & 0.453 $\pm$ 0.028 & 0.759 $\pm$ 0.036 & 0.706 $\pm$ 0.028 \\
\addlinespace[1pt]
Forceps major & Reference scan & 0.598 $\pm$ 0.020 & 0.789 $\pm$ 0.039 & -- \\
 & NPC & \textbf{0.594 $\pm$ 0.021} & 0.771 $\pm$ 0.032 & \textbf{0.846 $\pm$ 0.010} \\
 & subsampled scan & 0.604 $\pm$ 0.018 & \textbf{0.779 $\pm$ 0.038} & -- \\
 & SH interpolation & 0.518 $\pm$ 0.021 & 0.761 $\pm$ 0.037 & 0.806 $\pm$ 0.019 \\
\bottomrule
\end{tabular}
\end{table}
\begin{figure}[htbp]
\centering
\includegraphics[width=0.81\linewidth]{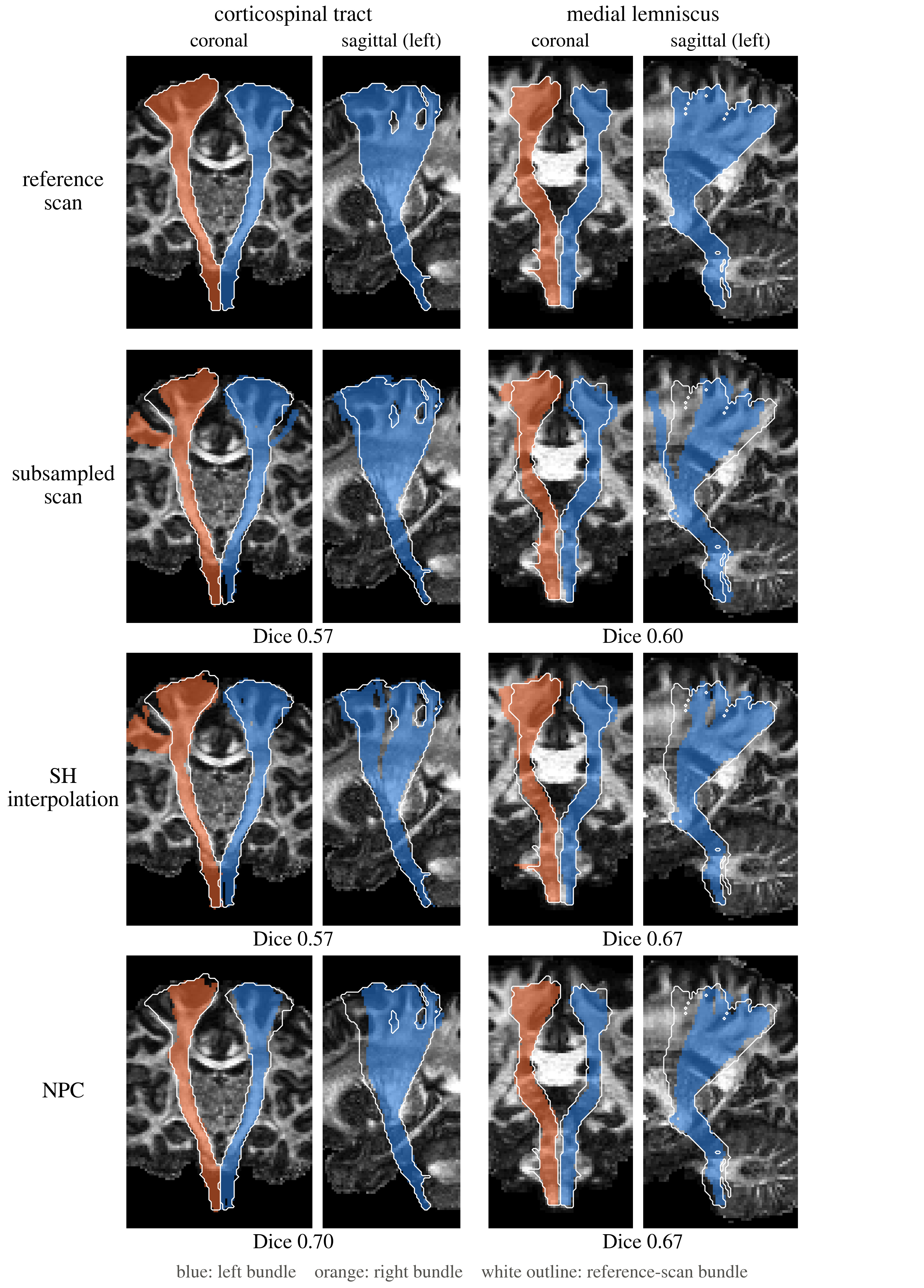}
\caption{\textbf{Automated segmentation of the corticospinal tract and the medial lemniscus} for one held-out subject after fitting 30 volumes. Rows (from top to bottom) represent the reference scan, subsampled scan, spherical-harmonic interpolation, our NPC model. Projections of the left-sided (blue) and right-sided (orange) bundles over the reference scan's FA map in coronal and left sagittal planes are shown with the white outline representing the segmented bundle from the reference scan. Dice scores between each prediction and the reference scan is listed below each bundle per condition.}
\label{fig:9}
\end{figure}

NPC gives the highest Dice of the three conditions for seven of the eleven bundles (Table~\ref{tab:4}), including the corticospinal tract (0.67 $\pm$ 0.04, against 0.61 $\pm$ 0.06 for the subsampled scan and 0.59 $\pm$ 0.07 for the interpolation) and the medial lemniscus (0.66 $\pm$ 0.03, against 0.63 $\pm$ 0.04 for the subsampled scan and 0.64 $\pm$ 0.05 for the interpolation), with the least overreach. An example test subject's automated corticospinal tract and medial lemniscus segmentations across the three conditions are compared to the reference in Figure~\ref{fig:9}. Spherical harmonic interpolation leads on the inferior longitudinal and uncinate fasciculi and the forceps major and minor. For the corticospinal tract and medial lemniscus bundles, NPC's bundle-mean FA is within 3\% of the reference scan, whereas the subsampled scan overestimates it and the interpolation underestimates it (Table~\ref{tab:5}). Overall, while NPC's bundles are smaller than the reference bundles (76 -- 83\% of their volume), they achieve better Dice scores over most segmented white matter tracts due to a far smaller degree of overreach with similar overlap. This holds when the baselines are trimmed to sizes similar to NPC's volume, keeping the densest voxels, with Dice falling to 0.65 $\pm$ 0.01 for the subsampled scan and 0.65 $\pm$ 0.02 for SH interpolation, against 0.69 $\pm$ 0.01 for NPC when compared to the reference scan across all fiber bundles. Of each condition's bundle volume, 0.76 $\pm$ 0.02 lies inside the reference bundle for NPC, against 0.64 $\pm$ 0.02 and 0.69 $\pm$ 0.02 respectively, which corresponds to higher positive predictive value (precision) of the segmented voxel being within the reference white matter tract.

Across white matter, ACC at b = 2000 s/mm\textsuperscript{2} is higher for NPC than for SH interpolation (0.838 $\pm$ 0.016 against 0.792 $\pm$ 0.019; n = 50) and NPC consistently outperforms SH interpolation on all 11 white matter tracts, Table~\ref{tab:5}. Across most bundles (10/11), NPC shares a closer FA to the reference scan, while MD is more mixed.

NPC sits between the two baselines on second peaks and crossing fibers. We count a second fiber when a voxel's second ODF peak exceeds 0.6 times the Otsu threshold of that condition's quantitative anisotropy map, DSI Studio's default, and classify white matter voxels as either single-fiber or crossing by comparing to the reference scan. NPC places a spurious second peak in 2.8 $\pm$ 0.2\% of single-fiber voxels, against 11.2 $\pm$ 1.2\% for the subsampled scan and 1.2 $\pm$ 0.1\% for SH interpolation, and detects a second peak in 33.8 $\pm$ 2.1\% of crossing voxels, against 54.5 $\pm$ 1.1\% and 13.1 $\pm$ 0.8\% (n = 10). 

\FloatBarrier
\subsection{Ablations}\label{sec:ablations}

\begin{figure}[htbp]
\centering
\includegraphics[width=0.78\linewidth]{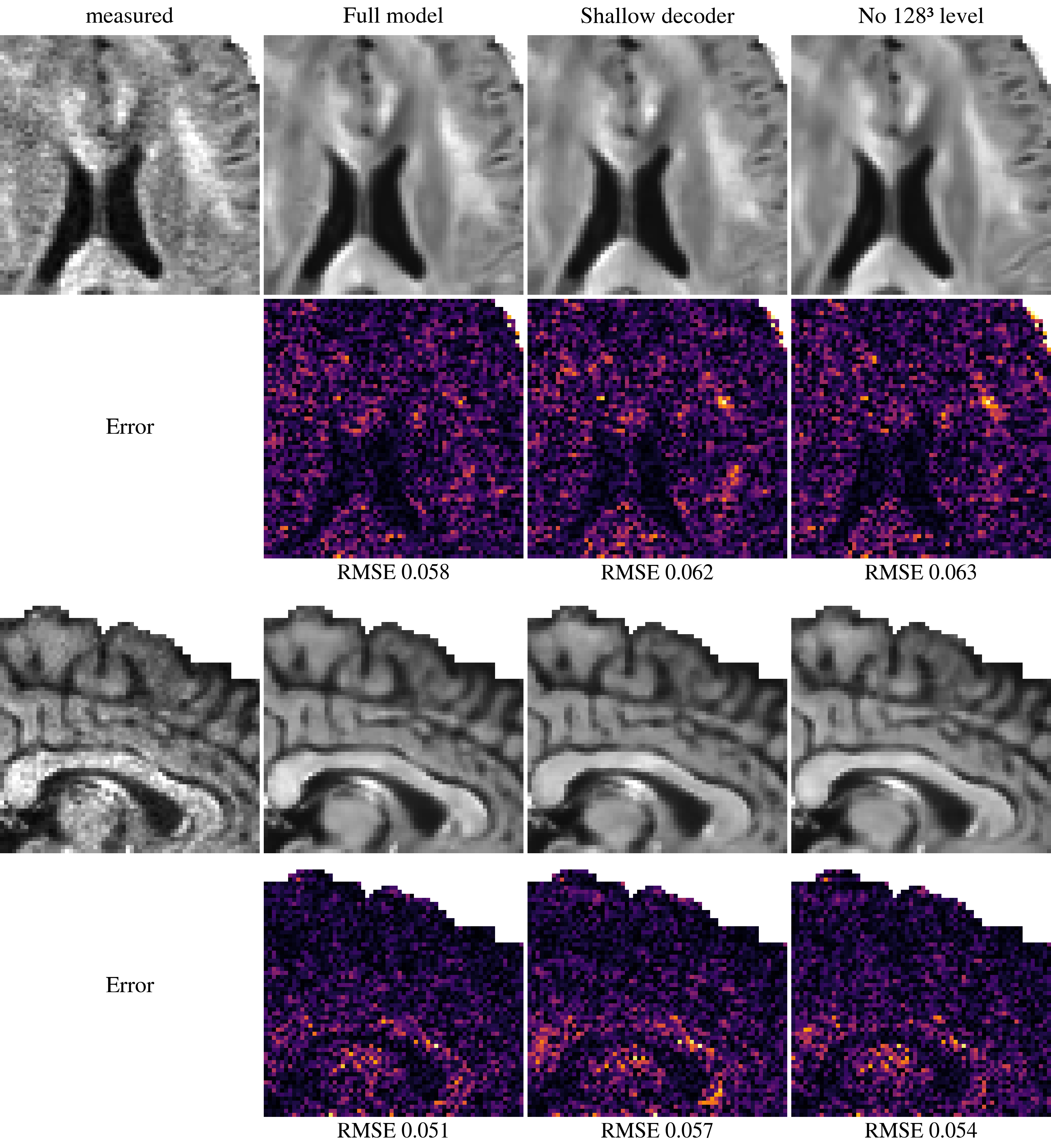}
\caption{\textbf{Full model and its two ablations on a held-out subject.} Measured followed by full, shallow decoder, and no $128^3$ model predictions and absolute error on a held-out b = 1000 volume in axial (top two rows) and sagittal (bottom two rows) crops. Each model is fitted using all of the subject's training volumes with its decoder frozen. Pixel intensities show $S/S_{0}$ over 0 -- 0.87 (axial) and 0 -- 0.75 (sagittal) with shared error color scale 0 -- 0.3. RMSE is over the brain voxels of the crop.}

\label{fig:10}
\end{figure}

On training subjects the deeper decoder lowers MSE from 0.0067 to 0.0064 and raises ACC from 0.828 to 0.852
(Table~\ref{tab:3}). Its three changes were adopted together because each improved angular accuracy in preliminary sweeps with each individual contribution at full scale not measured. Removing the 128\textsuperscript{3} level raises MSE to 0.0071 and lowers
ACC to 0.833, which with 15\% of the latent parameters matches the shallow decoder's angular accuracy.

When evaluated on the held-out subjects, both ablations have a lower ACC than the full model at every number of fitted volumes (Figure~\ref{fig:7};
one example subject shown in Figure~\ref{fig:10}): from all volumes, 0.820 for the shallow decoder and 0.803 without the 128\textsuperscript{3}
level, against 0.842. The shallow decoder matches the full model's MSE from ten volumes on, so its deficit is angular. Without the
128\textsuperscript{3} level MSE is higher at every budget (0.0088 against 0.0067 from all volumes).

\subsection{Information carried by the latents}\label{sec:code}
Without the 128\textsuperscript{3} table the code-only readout is similar (ACC 0.674 against 0.665), and the deeper decoder raises it from 0.603 to 0.665.

\begin{figure}[htbp]
\centering
\includegraphics[width=1\linewidth]{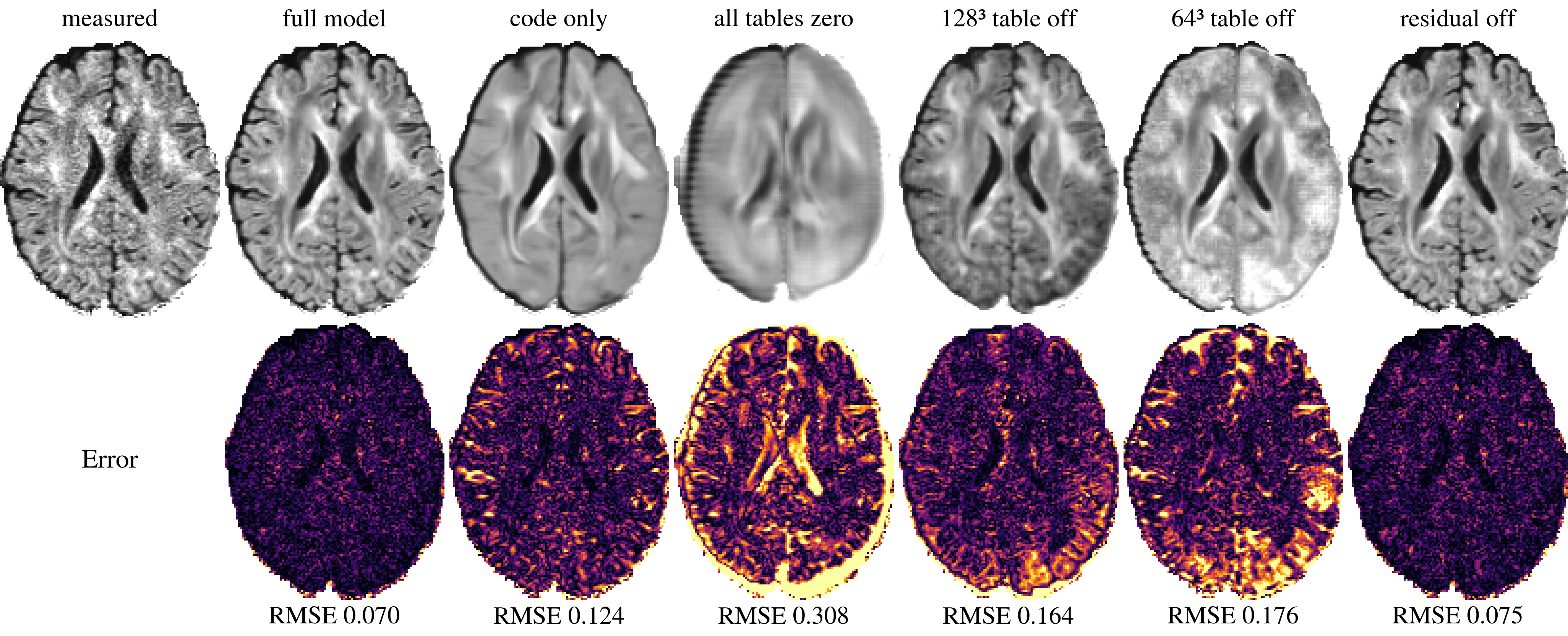}
\caption{\textbf{Decoding with parts of the latents removed} (same subject and volume as the top row of Figure~\ref{fig:3}). The first row shows the measured values followed by renders from the full model; with every table replaced by the hypernetwork's prediction from the global latent; all tables zero; and the 128\textsuperscript{3} level, the 64\textsuperscript{3} level or the asymmetry residual switched off alone. The global code retains each subject's ventricular and coarse white-matter anatomy, but loses its cortical and voxel-level detail. Pixel intensities are $S/S_{0}$ scaled to 0 -- 0.78 with absolute error shown below the predictions with error color scale of 0 -- 0.35.
}
\label{fig:11}
\end{figure}

Every component carries content the decoder relies on (Table~\ref{tab:6}, Figure~\ref{fig:11}): switching off any single table
level lowers ACC from 0.852 to 0.67 -- 0.73. The asymmetry residual, the smallest latent and the only one pulled toward zero rather than
toward a prediction from the code, still lowers ACC to 0.774 when removed; it is the only latent that can represent left--right
differences, since the other tables are shared by the two hemispheres.

\begin{table}[htbp]
\centering
\caption{\textbf{Decoding without the per-subject tables.} ACC on the 947 training subjects of Table~\ref{tab:3} (mean $\pm$ SD),
for three readouts of each trained model: all latents; code only, in which every table is replaced by the hypernetwork's prediction
from the code; and all tables zero.}
\label{tab:6}
\small
\setlength{\tabcolsep}{4.5pt}
\resizebox{\ifdim\width>\linewidth\linewidth\else\width\fi}{!}{%
\begin{tabular}{llc}
\toprule
Model & Readout & ACC \\
\midrule
Full model & all latents & \textbf{0.852 $\pm$ 0.016} \\
 & code only & 0.665 $\pm$ 0.018 \\
 & all tables zero & 0.340 $\pm$ 0.023 \\
Shallow decoder & all latents & 0.828 $\pm$ 0.017 \\
 & code only & 0.603 $\pm$ 0.022 \\
 & all tables zero & 0.098 $\pm$ 0.018 \\
No 128\textsuperscript{3} level & all latents & 0.833 $\pm$ 0.016 \\
 & code only & \textbf{0.674 $\pm$ 0.017} \\
 & all tables zero & 0.415 $\pm$ 0.024 \\
\bottomrule
\end{tabular}}
\end{table}

\FloatBarrier
\section{Discussion}\label{sec:discussion}

We demonstrate that a single decoder, shared by 1,015 subjects, with individual anatomy carried by per-subject latents, can reproduce the measured signal of novel gradient directions on unseen subjects with only a small loss of accuracy. Accuracy continues to be relatively well-preserved when fitting up to ten acquisitions during test-time optimization and falls steeply below five, the junction at which the fitted tables become under-determined. The ablations separate the contributions of the decoder and of the latents. The decoder contributes as much to angular accuracy as the finest feature table. Every level of the hierarchy carries content the decoder uses, and what the code alone predicts is not significantly changed by removing the finest table, which the hypernetwork never predicts, suggesting that only global anatomy is represented in the code.

For tractography, the main finding is that, at 30 fitted volumes, NPC reaches a Dice score similar to or higher than either baseline condition over the majority of fiber bundles, primarily attributable to its lower overreach. This profile can suit some clinical questions better than others. In surgery, the aim is to leave the tract intact~\cite{wu2007clinical} and smaller fiber bundles can make the margin look wider than it actually is. In neuromodulation, where the target can correspond to a white matter tract location, NPC's precision is higher, 0.76 $\pm$ 0.02 against 0.64 $\pm$ 0.02 for the subsampled scan and 0.69 $\pm$ 0.02 for SH interpolation. These findings suggest that it is better suited to finding the right target than to determining a safe margin. NPC's angular signal also agrees more closely with the reference with higher mean ACC, 0.838 $\pm$ 0.016 for NPC versus 0.792 $\pm$ 0.019 for SH interpolation, across white matter as well as all evaluated white matter tracts. Additionally, mean bundle FA matched more closely with that of the reference scan for nearly all evaluated bundles, suggesting that NPC may help deliver better quantitative measurements for fiber bundles in which these metrics are used for prognostication or monitoring of disease progression.


\subsection{Limitations}\label{sec:limitations}

This study has two main limitations, primarily relating to generalizability and downstream evaluation. NPC was trained on data consisting of only healthy young adults at a single site and scanner and its ability to translate to other scanners, populations, and pathological conditions remains untested. The learned prior also likely favors anatomy resembling the training cohort, which contains siblings and relatives. Secondly, the downstream evaluation measures agreement with automated tractography labels derived from the reference scan. These labels were not independently verified and its correspondence with anatomical ground truth is undetermined. Furthermore, valuation was only performed on ten subjects at one fitting budget using DSI Studio's default thresholds. While NPC's higher precision and agreement with the reference scan is higher, it does not establish that this can be directly used to localize a treatment target, which would need further investigation in the clinical setting.

\section{Conclusion}

We introduced NPC, an anatomically grounded neural parametric representation in which a single decoder leverages a shared anatomic prior, learned across more than 1,000 subjects, to model diffusion signal while subject-specific latent variables carry individual anatomy. NPC can fit unseen subjects scanned with different acquisition protocols with any number of acquisition volumes to be reconstructed along any gradient direction. 

This design should be easily extendable to larger cohorts with the natural next step to test whether scaling across multiple sites and scanners as well as diverse patient populations, including various disease pathologies, can improve the model's performance. This would help identify whether this shared anatomical prior can be useful beyond healthy young adults and utilized in the treatment of disease.

\bibliographystyle{unsrtnat}

\bibliography{refs}

\end{document}